\documentclass[fleqn,usenatbib]{mnras}

\usepackage{newtxtext,newtxmath}

\usepackage[T1]{fontenc}

\DeclareRobustCommand{\VAN}[3]{#2}
\let\VANthebibliography\thebibliography
\def\thebibliography{\DeclareRobustCommand{\VAN}[3]{##3}\VANthebibliography}

\usepackage{scalerel,tikz}
\usetikzlibrary{svg.path}
\definecolor{orcidlogocol}{HTML}{A6CE39}
\tikzset{orcidlogo/.pic={
		\fill[orcidlogocol] svg{M256,128c0,70.7-57.3,128-128,128C57.3,256,0,198.7,0,128C0,57.3,57.3,0,128,0C198.7,0,256,57.3,256,128z};
		\fill[white] svg{M86.3,186.2H70.9V79.1h15.4v48.4V186.2z}
		svg{M108.9,79.1h41.6c39.6,0,57,28.3,57,53.6c0,27.5-21.5,53.6-56.8,53.6h-41.8V79.1z M124.3,172.4h24.5c34.9,0,42.9-26.5,42.9-39.7c0-21.5-13.7-39.7-43.7-39.7h-23.7V172.4z}
		svg{M88.7,56.8c0,5.5-4.5,10.1-10.1,10.1c-5.6,0-10.1-4.6-10.1-10.1c0-5.6,4.5-10.1,10.1-10.1C84.2,46.7,88.7,51.3,88.7,56.8z};
}}
\newcommand\orcidicon[1]{\href{https://orcid.org/#1}{\mbox{\scalerel*{
				\begin{tikzpicture}[yscale=-1,transform shape]
					\pic{orcidlogo};
				\end{tikzpicture}
			}{|}}}}

\usepackage{hyperref}

\usepackage{graphicx}	
\usepackage{subcaption} 
\usepackage{amsmath}	
\usepackage{booktabs} 
\usepackage{comment}

\title[21-cm constraints on exotic heating]{Effective-model approach to exotic heating with the 21-cm power spectrum}

\author[Daniela Montes-Doria et al.]{
Daniela Montes-Doria~\orcidicon{0009-0009-2490-1560},$^{1}$\thanks{E-mail: daniela.montesdoria@anu.edu.au}
Yuxiang Qin~\orcidicon{0000-0002-4314-1810}$^{1}$\thanks{E-mail: Yuxiang.L.Qin@gmail.com},
Laura Lopez-Honorez~\orcidicon{0000-0002-4149-3935}$^{2,3}$
\thanks{E-mail: llopezho@ulb.be}, and
Gaétan Facchinetti$^{2}$
\\
$^{1}$Research School of Astronomy and Astrophysics, \href{https://ror.org/019wvm592}{Australian National University}, Canberra, ACT 2611, Australia\\
$^{2}$Service de Physique Th\'eorique, \href{https://ror.org/01r9htc13}{ Universit\'e Libre de Bruxelles}, B-1050 Brussels, Belgium\\
$^{3}$ Theoretische Natuurkunde \& The International Solvay Institutes, \href{https://ror.org/006e5kg04}{Vrije Universiteit Brussel}, B-1050 Brussels, Belgium}

\pubyear{2026}

\begin{document}
\raggedbottom
\label{firstpage}
\pagerange{\pageref{firstpage}--\pageref{lastpage}}
\maketitle

\begin{abstract}
The 21-cm signal is sensitive to the thermal history of the intergalactic medium, providing a promising probe of exotic energy injection. Connecting such measurements to particle physics requires specifying a microscopic model and following its energy-deposition cascade. We introduce an effective description of the redshift-dependent energy-deposition history and use simulation-based inference to separate the reconstruction of exotic heating from its particle-physics interpretation. As an illustrative application, we consider dark matter (DM) decay into $e^-e^+$ pairs. We use \textit{DarkHistory} to construct a physically motivated prior and \textit{exo21cmFAST} to predict the 21-cm signal. Using mock {\it SKA}-Low observations, we find that the exotic-heating amplitude is recovered more robustly than its redshift evolution. For detectable DM contributions, the typical width of the 68 per cent credible interval on the heating amplitude is ${\sim}0.17$~dex, i.e.\ the amplitude is constrained to within a factor of ${\sim}1.2$, whereas the heating-history shape is constrained only over a restricted range of signal strengths. Consequently, the mapped $(m_\chi, \tau_\chi)$ posterior is confined to a narrow iso-amplitude relation but can remain broad and multi-modal in DM mass. In the absence of detectable DM heating, we obtain lower lifetime limits reaching ${\sim}10^{30}$~s around $m_\chi\sim10^8$--$10^9 {\rm eV}/c^2$ for the optimistic weak galaxy heating scenario, assuming 1080 hours of observation. Our results confirm that future 21-cm measurements can constrain the thermal impact of exotic energy injection. The effective description provides an interface between cosmological inference and particle models, making explicit which constraints arise from the measured history and which depend on the particle-physics mapping.
\end{abstract}




\section{Introduction}

The properties of the early Universe, as well as the formation of the first stars and galaxies, can be studied through the 21-cm signal, which originates from the spin-flip transition between the two hyperfine ground states of neutral hydrogen \citep{Furlanetto2006, Pritchard2012}. During the Dark Ages, neutral hydrogen traces the underlying matter and dark matter (DM) density
distribution. During Cosmic Dawn, when the first luminous sources form, the signal becomes sensitive to the heating and radiation produced by these early objects, and throughout the Epoch of Reionization (EoR) it encodes the ionization properties of the first galaxies, which eventually ionize the intergalactic medium (IGM).

This wealth of information has motivated extensive efforts to detect the signal, through measurements of the global 21-cm signal, e.g. with EDGES \citep{Bowman2018}, SARAS \citep{Singh2021} and PRIZM \citep{philip2019}, and through interferometric observations of its spatial fluctuations, e.g. with HERA \citep{DeBoer2016, TheHERACollaboration2022}, the MWA
\citep{Trott2020, nunhokee2025} and LOFAR \citep{vanHaarlem2013, Greig2020}. In the near future, the Square Kilometre Array (SKA;\citealt{Koopmans_2015, Weltman2019}) is expected to substantially improve the sensitivity of 21-cm power-spectrum measurements.

On the theoretical side, considerable effort has been devoted to understanding how the first stars and galaxies shape the 21-cm signal through their production of Ly$\alpha$ photons, X-rays and ionizing radiation \citep[see][for reviews]{Furlanetto2006, Pritchard2012, Barkana2016_1}.
Semi-numerical frameworks such as \textit{21cmFAST} \citep{Mesinger2010, Murray2020} model these processes through scaling relations linking galaxy properties, such as the star formation efficiency and X-ray luminosity, to the properties of their host haloes. Such approaches have been used to constrain the parameters of atomic-cooling galaxies (ACGs), primarily linked to Population~II star formation \citep[e.g.][]{Greig_2017, Park2018}, and have been extended to
molecular-cooling galaxies (MCGs) associated with Population~III stars \citep{Qin_2020_I, Qin2021, Munoz2022}. However, the properties of these sources remain highly uncertain
\citep[e.g.][]{TheHERACollaboration2022, 2023HERA}.

This standard picture attributes the changes in the IGM entirely to radiation from the first galaxies, but the 21-cm signal responds to any process that modifies the temperature or ionization state of neutral gas. Additional mechanisms include heating by CMB photons through resonant scattering \citep{Venumadhav_2018}, by Ly$\alpha$ photons through the recoil of
scattering atoms \citep{Mittal2021}, by shocks associated with structure formation \citep{Furlanetto_2004}, and by cosmic rays from the first supernovae \citep{Leite_2017, Jana_2018}. Non-standard scenarios include for example DM--baryon scattering \citep{Tashiro_2014, Munoz_2015, Barkana_2018, Barkana_2018b, Kovetz_2018}, DM interactions with light degrees of freedom \citep{Mosbech2022, Dandoy_2026,Escudero:2018thh, Munoz:2020mue}, warm DM \citep{Sitwell_2014,Safarzadeh:2018hhg, Lopez-Honorez:2018ipk, Mu_oz_2020, Schosser:2024aic, Decant:2024bpg}, an excess radio background \citep{Feng_2018}, primordial magnetic fields \citep{Schleicher_2009, Facchinetti2026}, accretion onto or evaporation of primordial black holes
\citep{Mena_2019,sun2025,Agius2025,Thoss2026}, and energy injection from DM annihilation or decay, which is the focus of this work~\citep{Valdes-2010,Evoli_2014, Lopez-Honorez2016,Liu_2018, Clark:2018ghm, D_Amico_2018, Mitridate_2018, Facchinetti_2024, Sun2023, QinW2024, AgiusSlatyer2025, sun2025, Lopez-Honorez:2026bzj, Mosbech:2026hlq}. Several of these may produce signatures comparable in amplitude to those of standard astrophysical sources.

The nature of DM, which constitutes roughly a quarter of the energy content of the Universe, remains unknown despite decades of experimental effort \citep{PandaX-II:2017hlx, XENON:2018voc, LZ2022lsv, Planck2020}, and a wide range of particle candidates has been proposed \citep[see][and references therein]{Cirelli2024}. If DM decays or annihilates into Standard Model (SM) particles (e.g. $e^-e^+$, $\gamma\gamma$ or any other SM pair), part of the injected energy heats, ionizes and excites the IGM \citep{Shull:1985, Adams:1998nr, Chen2004, Padmanabhan:2005es, Slatyer2009,Furlanetto_2006, Slatyer_2013, Slatyer_2016,Liu_2019DH}. Such energy injection is already constrained by CMB data~\citep{Slatyer2009, Slatyer_2017, Capozzi_2023, Mosbech:2026hlq,Myers_2025},  Ly$\alpha$ forest observations \citep{Liu_2021}, and astrophysical data from X- and $\gamma$-ray observations, cosmic ray measurements, and gas heating \citep[see][and references therein]{Cirelli2024}. The 21-cm signal offers a complementary window onto cosmic dawn, when exotic heating can affect the IGM before the first galaxies dominate its thermal evolution. Its sensitivity can exceed existing limits over some mass ranges, although the improvement depends on the assumed astrophysical model \citep{Evoli_2014, Lopez-Honorez2016, Liu_2018, Lopez-Honorez2024, sun2025, Agius2025, AgiusSlatyer2025}.

Recent studies have forecast HERA sensitivity for DM decay. In particular, \citet{Facchinetti_2024} modeled spatially homogeneous energy injection with \textit{exo21cmFAST}\footnote{\url{https://github.com/gaetanfacchinetti/exo21cmFAST}} for DM decay into $e^-e^+$ and $\gamma\gamma$ pairs. For 1000~h of observations, they forecast lifetime bounds up to three orders of magnitude stronger than existing CMB and Ly$\alpha$ constraints when only ACGs provide astrophysical heating. Including MCGs reduces this improvement to two orders of magnitude through degeneracies with early astrophysical heating. Independently, \citet{Sun2023} developed \textit{DM21cm}, incorporating spatially inhomogeneous energy injection and deposition, improving the analysis of~\cite{Facchinetti_2024}. For 1080~h of observations, they forecast lower lifetime limits reaching $\sim 10^{28}$\,s for sub-GeV DM decaying into $e^-e^+$. Within the same setup, the homogeneous and inhomogeneous treatment yield similar limits, despite different small-scale power predictions. In some cases, the homogeneous approximation gives bounds stronger by $\mathcal{O}(10)$ per cent level. This is related to the fact that even though energy injection is boosted by the presence of DM inhomogeneities, stronger degeneracies with astrophysics parameters are encountered. Both studies jointly constrain DM and astrophysical parameters using Fisher matrices; a complementary Bayesian analysis would explore these degeneracies beyond the local Gaussian approximation.

A further difficulty is the size of the DM model space: even a single scenario depends on the particle mass, lifetime or cross-section, final states and branching ratios \citep{Slatyer_2013, Liu_2019DH}. Model-by-model analyses must be repeated for each scenario, which is computationally expensive and limits their applicability to large parameter scans. For the CMB, this is circumvented by summarizing any s-wave annihilation and decay model with a single redshift-independent effective efficiency \citep{Galli_2009,Galli_2011,Finkbeiner_2012, Slatyer2016, Slatyer_2017}. In contrast, the 21-cm signal probes the thermal history across multiple epochs and is sensitive to both the amplitude and the evolution of exotic heating. This motivates extending the effective-description strategy used for the CMB to retain the redshift dependence of the heating history. 

In this work, we introduce a fitting function of the fraction of the injected energy deposited into the gas as a function of redshift as heat, with the contributions to ionization and excitation described through fixed ratios relative to heating. As already mentioned, here we focus on DM decays to $e^-e^+$ but similar approach could be followed for other inelastic processes of final states.  Fitting functions for the deposition efficiency of annihilating DM were already provided by \citet{Slatyer2009}, mainly around recombination but also down to $z\sim10$; here we adopt such a description of the heating efficiency over the redshifts probed by the 21-cm signal and use it directly as the basis of the inference. Because the 21-cm signal depends on such exotic physics mainly through energy injection into heat \citep[although see][]{AgiusSlatyer2025}, the heating history provides a good approximate description of its impact on the observables, and constraints placed on it apply to any scenario producing a comparable
heating history. The goal of this approach is to enable a model-agnostic exploration of exotic energy injection, in which constraints are placed directly on the heating history and subsequently mapped onto underlying scenarios such as DM decay or, potentially, annihilation.

This paper is organized as follows. Section~\ref{sec:model} presents the physics of the 21-cm signal and the treatment of exotic energy injection from DM decay, and introduces our effective model (EF) of the heating deposition, comparing its predictions with those of \textit{DarkHistory}\footnote{\url{https://github.com/hongwanliu/DarkHistory}}. The latter is a public code package calculating precisely modified cosmic ionization, excitation and thermal histories with DM and other exotic energy injections.
Section~\ref{sec:inference} describes how exotic heating is inferred from the 21-cm signal, including the priors on the EF and astrophysical parameters, the simulation-based inference framework, and the generation of training sets, mock observations and SKA thermal noise. Section~\ref{sec:results} presents our constraints on exotic heating and DM properties, both in the absence of a DM contribution and for the recovery of a non-zero one, and Section~\ref{sec:conclusions} summarizes our conclusions. Appendix~\ref{appendix:A} discusses the applicability of the EF to other injection scenarios, and Appendix~\ref{sec:convergence} addresses the training and convergence of the inference. Throughout, we assume a
$\Lambda$CDM cosmology with $(\Omega_{\rm m}, \Omega_{\rm b}, \Omega_\Lambda, h, \sigma_8, n_{\rm s}) = (0.31, 0.049, 0.69, 0.68, 0.81, 0.97)$ \citep{Planck2020}.

\section{From particle physics to the 21-cm signal}
\label{sec:model}

In this section, we establish the connection between exotic energy injection and the 21-cm signal. We first summarize how the thermal, ionization, and excitation state of the IGM enters the 21-cm brightness temperature. We then describe how energy released by DM decay is converted into these quantities through the corresponding deposition efficiencies. Finally, motivated by the large separation between the underlying particle physics and the scales probed by 21-cm observations, we introduce and validate an effective description of the resulting exotic heating history.

\subsection{The thermal and ionization response of the 21-cm signal}

The redshifted 21-cm signal is observed through the differential brightness temperature of neutral hydrogen relative to the CMB \citep{Furlanetto2006}
\begin{eqnarray}
  \delta T_{\rm b} \approx 20 x_{\rm {HI}} (1 + \delta_{\rm b}) \left(  \frac{\Omega_{\rm b}h^{2}}{0.023} \right) \left(  \frac{0.15}{\Omega_{\rm m}h^{2}} \frac{1+z}{10} \right)^{1/2}  \nonumber\\ \left( 1 - \frac{T_{\gamma}}{T_{\rm s}} \right) 
  \left( 1 + \frac{1}{H} \frac{dv_r}{dr}\right)^{-1} 
  \rm mK \, ,
    \label{eq:1.0} 
\end{eqnarray}
where $T_{\gamma}$ denotes the CMB temperature, $x_{\text{HI}}$ is the neutral hydrogen fraction, $\delta_{b}$ is the baryonic overdensity, and the final term accounts for the velocity gradient along the line of sight. The spin temperature, $T_{s}$, which quantifies the relative population of the two hyperfine levels, can be computed through
\begin{equation}
   T_{s}^{-1} = \frac{T^{-1}_{\gamma} + x_{c} T^{-1}_{k} + x_{\alpha} T^{-1}_{c} }{1 + x_{c} + x_{\alpha}} \,,
   \label{eq:1.1} 
\end{equation}
where $T_{k}$ is the kinetic temperature of the gas, and $T_{c}$ is the effective color temperature, which is closely coupled to the kinetic gas temperature under the conditions of interest, $T_{c} \sim T_k$ \citep{Field1959,Hirata_2006}. The coefficients $x_{c}$ and $x_{\alpha}$ quantify collisional coupling and Ly$\alpha$ coupling through the Wouthuysen-Field effect \citep{Wouthuysen1952, Field1958}, respectively. 

Equation~\eqref{eq:1.0} illustrates that the 21-cm signal is controlled primarily by the neutral fraction and by the thermal state of the IGM through the ratio $T_\gamma/T_s$. At sufficiently high redshift, collisions couple $T_s$ to $T_k$. As the Universe expands and the density decreases, this coupling becomes inefficient and $T_s$ approaches $T_\gamma$, suppressing the 21-cm signal. In the conventional galaxy-driven picture, the first luminous sources subsequently establish a Ly$\alpha$ background that couples $T_s$ to $T_k$ again, while their X-ray emission heats the gas and ionizing radiation progressively reduces $x_{\rm HI}$. However, these processes need not be driven exclusively by galaxies. Additional sources of energy injection, including DM decay or annihilation, can also heat, ionize, and excite the IGM \citep{Shull:1985, Adams:1998nr, Chen2004, Padmanabhan:2005es,Furlanetto_2006}, modifying its evolution both before and alongside the growth of the galactic radiation backgrounds \citep{Evoli_2014, Lopez-Honorez2016, Liu_2018, Sun2023, Lopez-Honorez2024,Facchinetti_2024,QinW2024,  sun2025, AgiusSlatyer2025}. The 21-cm signal therefore probes the combined effects of conventional astrophysical and possible exotic energy sources.

The gas kinetic temperature evolves according to
\begin{equation}
     \dot{T}_{k} = \frac{2}{3 k_{B} (1 + x_{e})}   \sum_{p} \epsilon_{p} + \frac{2 T_{K}}{3 n_{b}} \dot{n}_{b} - \frac{T_{K}}{1 + x_{e}} \dot{x}_{e}\,,
     \label{eq:Tk}
\end{equation}
where overdots denote derivatives with respect to cosmic time, $k_B$ is the Boltzmann constant, $n_b$ is the physical baryon number density, and $x_e$ is the free-electron fraction in the predominantly neutral IGM. The quantity $\epsilon_p$ denotes the heating rate per baryon from process $p$. The sum includes conventional contributions, such as Compton scattering and heating by galactic X-rays, together with any additional exotic contribution, which we denote by $\epsilon_{\rm exo}$. The remaining terms account for adiabatic temperature evolution and changes in the number of particles sharing the thermal energy.

Similarly, the ionization state of neutral gas evolves as
\begin{equation}
\dot{x}_{e} =
\sum_p \Lambda_{\rm ion,p}
- \alpha_A C x_e^2 n_b f_H,
\label{eq:xe}
\end{equation}
where $\Lambda_{\rm ion,p}$ is the ionization rate per baryon sourced by process $p$, while $\alpha_A$, $C$, and $f_H$ are the case-A recombination coefficient, the clumping factor, and the hydrogen number fraction, respectively. Both conventional and exotic sources may contribute to the ionization term. Energy deposited into atomic excitation can additionally generate Ly$\alpha$ photons and modify $x_\alpha$ in equation~\eqref{eq:1.1}. Thus, an exotic source need not couple directly to the hyperfine transition to affect the 21-cm signal: its influence enters through the same heating, ionization, and excitation processes that govern the response to galactic radiation. We next describe these contributions for DM decay.

\subsection{From dark matter to IGM heating}
\label{sec:2.2}

We consider scenarios in which DM particles decay into electromagnetically interacting SM particles. In the main text we focus on decay into $e^-e^+$ pairs, while decay into $\gamma\gamma$ and DM annihilation are discussed in Appendix~\ref{appendix:A}. Assuming that the relevant species constitutes the full DM abundance the energy injected per unit physical volume and time by decay is
\begin{equation}
\left(\frac{dE}{dVdt}\right)_{\rm inj}^{\rm decay}
=
(1+z)^3
\frac{\rho_{\rm \chi,0}c^2}{\tau_{\chi}},
\label{eq:2.1}
\end{equation}
where $\rho_{\rm \chi,0}$ is the present-day DM mass density and $\tau_{\chi}$ is the decay lifetime, assumed here to be much longer than the age of the Universe. 

The injected particles do not generally deposit all of their energy into the IGM instantaneously. Instead, they lose energy through interactions with the CMB and the gas, producing secondary particles and distributing part of the injected energy among heating, ionization, and Ly$\alpha$ excitation. The fraction of energy deposited into each of these channels can be written as
\begin{equation}
\epsilon_{\rm exo,c}(z)
\equiv
\frac{f_{\rm c}(z)}{n_{\rm b}}
\left(\frac{dE}{dVdt}\right)_{\rm inj},
\label{eq:2}
\end{equation}
where the dimensionless deposition efficiency $f_{\rm c}(z)$ encapsulates the particle cooling and energy-deposition processes that convert injected energy into channel $c = \{{\rm heat},\, {\rm ion\,H},\, {\rm ion\,He},\, \alpha \}$ denoting gas heating, hydrogen ionization, helium ionization, and Ly$\alpha$ excitation, respectively \citep{Slatyer_2013, Slatyer_2016, Liu2019, liu2023}. It gives deposition rate at a given redshift accounting for the energy losses, redshifting, and delays that occur between injection and deposition. In this work, we express the deposition efficiency for ionization and excitation relative to heating through the ratios $c_{\rm ion,H} = f_{\rm ion,H}/f_{\rm heat}$, $c_{\rm ion,He} = f_{\rm ion,He}/f_{\rm heat}$,  and $c_{\rm \alpha} = f_{\rm \alpha}/f_{\rm heat}$.

For a fixed particle mass and injection channel, $f_{\rm heat}$ can evolve substantially with redshift. This evolution reflects the different energy-loss processes experienced by the injected electrons and photons in a changing cosmological background. Electrons cool through two main mechanisms: at high energies, they lose energy mainly by inverse Compton scattering (ICS) off CMB photons, whereas at low energies they deposit their energy directly into the IGM through collisional heating, excitation, and ionization. The photons, both injected and produced by ICS, cool in turn through photoionization at low energies and through Compton scattering at intermediate energies. At higher energies, pair production on atoms and on CMB photons, and photon–photon scattering become relevant. These energy losses compete with the expansion of the Universe. At high redshift, the denser environment generally makes them fast compared with the Hubble rate, whereas towards lower redshift the Universe becomes increasingly transparent, so that photons can travel and redshift for a long time before depositing their energy, or lose part of it before it can be deposited (see e.g.~\citealt{Finkbeiner_2012}, \citealt{Slatyer2009} or \citealt{Slatyer_2013} for a detailed description of these processes, which apply to the products of both annihilation and decay).

For the decay scenario considered here, the resulting heating efficiency therefore has a smooth but non-trivial redshift dependence, whose detailed shape reflects the energies and species of the injected particles and the processes through which they lose energy. This behaviour motivates the flexible redshift-dependent description introduced below.

\subsection{An effective description of exotic heating}

There is an enormous separation between the physical scales probed by the cosmological 21-cm signal and those governing its underlying sources. On the cosmological scales relevant to 21-cm observations, the detailed physics of individual star-forming regions is unresolved. Consequently, even models of the conventional astrophysical contribution rely on effective or sub-grid prescriptions for processes such as star formation, ionizing escape, and X-ray production \citep{Mesinger2018, Choudhury2018MNRAS.481.3821C, Park2018}. The disparity is even larger for particle DM energy injection, whose underlying interactions occur on  microscopic scales. Moreover, currently proposed DM scenarios span a wide range of particle masses, interactions, channels, and injection spectra (see e.g.~\citealt{ Cirelli2024}). Rather than selecting one microscopic description at the outset, we seek to constrain the resulting energy-deposition history while remaining comparatively agnostic about the DM properties (see also~\citealt{Slatyer2009} for earlier attempts).

As discussed in Section~\ref{sec:2.2}, the heating efficiency evolves as particle cooling and energy deposition respond to the changing cosmological environment. After exploring several functional forms, we adopt a Schechter-like parameterization,
\begin{equation}
f_{\rm heat}(z) = f_0\, e^{a(z-z_0)} \left(\frac{1+z}{1+z_0}\right)^{b},
\label{eq:3.1}
\end{equation}
where we fix the pivot redshift to $z_0=15$. The normalization $f_0=f_{\rm heat}(z_0)$ sets the overall amplitude of the heating efficiency, while $a$ and $b$ control its redshift evolution. The combination of the exponential and power-law terms allows both the overall slope and its variation with redshift to change.  
We refer to this description as our effective model (EF).

The normalization relevant to the 21-cm signal is the amplitude of the deposited heating rate rather than $f_{\rm heat}$ alone. For DM decay, combining equations~\eqref{eq:2.1} and~\eqref{eq:2} shows that the overall normalization enters only through
\begin{equation}
\widehat{f}_0\equiv\frac{f_0}{\tau_{\chi}}.
\label{eq:decay_amplitude}
\end{equation}
Within the long-lived-decay approximation adopted here, $f_0$ and $\tau_{\chi}$ are therefore completely degenerate in the forward model. We consequently use $\widehat{f}_0$, with units of ${\rm s}^{-1}$, as the free amplitude parameter rather than sampling $f_0$ and $\tau_{\chi}$ independently. 

Although heating is our primary focus, we retain the accompanying ionization and excitation channels introduced in Section~\ref{sec:2.2}, describing them through the redshift-independent ratios $c_{\rm ion,H}$, $c_{\rm ion,He}$, and $c_\alpha$. For each \textit{DarkHistory} energy deposition efficiency used to construct the prior (Section~\ref{sec:ef_prior}), we determine these coefficients from their median over redshift between 5 and 35 as they vary little for most of the masses considered. Appreciable variations occur only for $m_{\chi}c^2 \simeq [10^{7} - 10^{8.5}] \,\rm eV$, where the deposition is dominated by photons produced by ICS of the CMB, so that the partition of the energy among the channels significantly changes with redshift. However, the robustness checks shown in the next section retain the full redshift dependence of all deposition channels from \textit{DarkHistory}; the agreement shown there therefore supports this approximation at the level of the 21-cm observables. 

We nevertheless allow the ratios to vary as independent parameters in the inference, rather than fixing the energy partition to that predicted by a particular DM model. The full decay EF consequently has six parameters:
\begin{equation}
    \boldsymbol{\theta}_{\rm EF}\equiv\{\widehat{f}_0,a,b,c_{\rm ion,H},c_{\rm ion,He},c_\alpha\}\,.
    \label{eq:thetaEF}
\end{equation}

We note that for the specific case of DM decay into $e^-e^+$ pairs, the EF introduces more free parameters than the underlying particle model itself with only the mass and lifetime. The purpose of this work is therefore not to reduce the dimensionality of a single, well-defined decay model. Instead, it provides a common phenomenological description of the resulting energy-deposition history, in which the overall amplitude and redshift evolution can be constrained directly from the 21-cm signal without committing at the outset to a particular microscopic realization. This additional flexibility is what makes the EF potentially useful beyond the specific $e^-e^+$ example considered here. Different decay channels, injection spectra, or other exotic energy-injection scenarios can in principle be mapped onto the same effective parameter space, provided that their deposition histories are sufficiently well described by the adopted functional form. In this work, we focus primarily on demonstrating that the EF accurately reproduces the heating histories and corresponding 21-cm observables for DM decay into $e^-e^+$ pairs. In Appendix~\ref{appendix:A}, we argue that the same parameterization could also describe representative examples from other DM scenarios, motivating its use as a common interface between 21-cm inference and a broader range of particle models.

It is also worth noting that our current EF development describes the deposition efficiencies as functions of redshift alone, without updating them in response to the evolving thermal and ionization state of the IGM. This neglects the feedback of changes in the gas state on subsequent energy deposition, commonly referred to as backreaction~\citep{Liu_2019DH}. Similarly, our approach considers only the spatially averaged exotic contribution while the injection rate of decaying DM traces the local DM density and the subsequent deposition also depends on the gas conditions and the propagation of the injected particles \citep{Sun2023}. These effects can therefore introduce spatial structure in the exotic heating field and, in turn, modify the 21-cm power spectrum. The spatially averaged treatment adopted here provides a useful first effective description of the exotic contribution, but these approximations should be revisited when backreaction or spatial fluctuations become important, particularly when interpreting a detected signal~\citep{Sun2023,sun2025}. We defer the development and validation of such an extension to future work.
\begin{figure*}
	\includegraphics[width=0.95\textwidth]{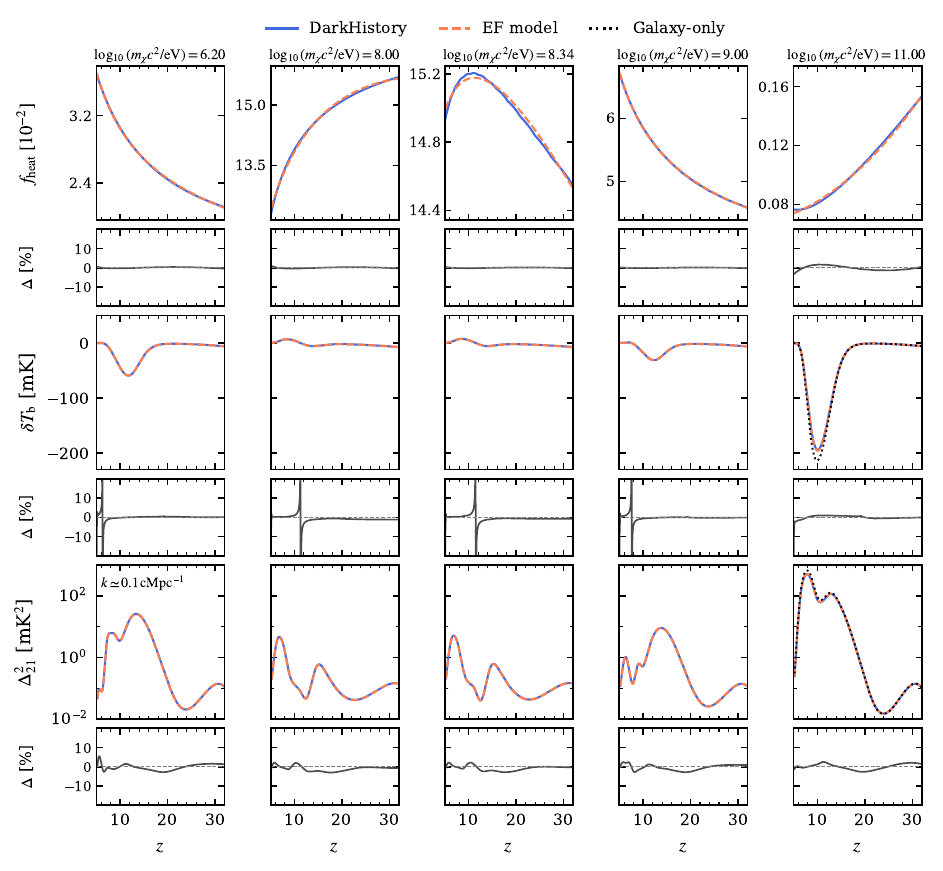}
    \caption{Comparison of the effective model (EF) with \textit{DarkHistory} (DH) for DM decay into $e^-e^+$ pairs with $L_{\rm x} = 10^{38.5}$ galaxy contribution (see more in Section \ref{sec:astro_prior}). Columns show five representative particle masses, with the lifetime fixed at $\tau_{\chi}=10^{27}\,{\rm s}$. The main panels show the heating efficiency $f_{\rm heat}$ (top), the global 21-cm signal (middle), and the 21-cm power spectrum at $k=0.1 {\rm cMpc}^{-1}$ (bottom). Black dotted lines in the rightmost column show the galaxy-only global signal and power spectrum. Each lower subpanel shows the corresponding percentage fractional difference between the EF and DH predictions. Fractional residuals in the global signal become large near $\delta T_{b}$ zero crossings even when the absolute differences are small.}
    \label{fig:f_gs_ps}
\end{figure*}

\subsection{Robustness of the effective description}

We first test whether equation~\eqref{eq:3.1} can reproduce physically motivated deposition histories. Detailed predictions for a specified particle model can be obtained using packages such as \textit{DarkHistory} \citep{Liu_2019DH} and \textit{ExoCLASS} \citep{Stocker_2018}. For instance, given injected electron, positron, and photon spectra, \textit{DarkHistory} follows the cooling of these particles and their secondary cascades, including the propagation of photons between redshifts, and calculates the fraction of the injected energy deposited into heating, ionization, and excitation. These calculations therefore provide the bridge between a microscopic particle model and the quantities entering the IGM evolution equations. 

We calculate $f_{\rm heat}(z)$ with \textit{DarkHistory} for DM decay into $e^-e^+$ pairs across the particle-mass range explored in this work (see Section~\ref{sec:inference}), and fit the EF to each resulting history using least squares. Figure~\ref{fig:f_gs_ps} shows five representative examples for a fixed lifetime of $\tau_{\chi}=10^{27}\,{\rm s}$, chosen such that the exotic heating appreciably modifies the 21-cm signal for several of the masses considered while remaining allowed by current CMB and IGM-temperature limits (see Fig.~\ref{fig:exclusion} and references therein). The upper panels demonstrate that the EF can reproduce a range of qualitatively different redshift dependencies, including histories that increase or decrease monotonically as well as those with a broad maximum. We find good agreement over most of the parameter space considered. Additional examples for decay into $\gamma\gamma$ and for DM annihilation are presented in Appendix~\ref{appendix:A}.

A close match in $f_{\rm heat}$ is useful, but the more relevant test is whether any residual differences propagate into appreciable differences in the predicted 21-cm observables. We therefore evolve both the original \textit{DarkHistory} deposition histories and their EF approximations through \textit{exo21cmFAST} \citep{Facchinetti_2024} to compute the resulting 21-cm signal. Before comparing these results, we first describe how strongly the 21-cm signal can respond to different exotic heating as shown in the middle and lower panels of Fig.~\ref{fig:f_gs_ps}. 

At the fixed lifetime shown here, changing the DM particle mass changes both the amplitude and redshift dependence of $f_{\rm heat}$, and the resulting 21-cm response is consequently non-monotonic with particle mass. This behaviour is set mainly by the energy of the photons produced when the injected $e^{-}e^{+}$ inverse-Compton scatter CMB photons. Electrons and positrons with kinetic energies of $\sim10$--$100$\,MeV upscatter CMB photons to $\sim10$\,eV--keV energies, at which these photons efficiently ionize and excite the gas \citep{Slatyer_2016, Slatyer_2017}. This is the case for the intermediate masses around $m_\chi c^{2}\sim10^{8}\,{\rm eV}$, which, as shown in the top panels of Fig.~\ref{fig:f_gs_ps}, also have comparatively large heating efficiencies that substantially reduce the depth of the global absorption signal. At higher masses, the upscattered photons are no longer efficient ionizers and escape more easily as the Universe becomes increasingly transparent at low redshift. The heating efficiency is therefore lower for $m_\chi c^{2}\sim10^{9}\,{\rm eV}$ and much smaller for $m_\chi c^{2}\sim10^{11}\,{\rm eV}$, which leaves the IGM  colder and produces a deep absorption trough. At the low-mass end, for $m_\chi c^{2}\sim10^{6.2}$\,eV, the injected particles are only mildly relativistic: the CMB photons they upscatter lie below the hydrogen excitation threshold and cannot be absorbed, and most of the injected energy is carried by the rest mass of the pair. A smaller fraction is still deposited, mainly through direct collisions of the $e^{-}e^{+}$ with the gas and through the photons produced by positron annihilation \citep{Slatyer2009, Slatyer_2013}. Thus, the deposited heating history depends non-trivially on the DM mass and, as illustrated in Appendix~\ref{appendix:A}, on the decay final state, and this is precisely the property that the EF is designed to isolate.

The power spectrum exhibits a similarly strong response. Although the exotic heating component is treated as spatially homogeneous in this work, it mainly changes the mean thermal state against which the spatially fluctuating density, galactic Ly$\alpha$, X-ray heating, and ionization fields are observed. A sufficiently large homogeneous heating contribution can therefore suppress the contrast in the 21-cm brightness-temperature field, whereas a colder IGM can amplify the fluctuations generated by the inhomogeneous astrophysical fields. This behaviour is particularly clear in the $m_\chi c^{2}=10^{11}\,{\rm eV}$ example, where the weak exotic heating preserves a deep global absorption trough and large power spectrum peaks, with both observables remaining close to the galaxy-only predictions. Conversely, the strongly heated intermediate-mass examples have global signals much closer to zero and considerably lower power.

Importantly, Fig.~\ref{fig:f_gs_ps} shows that the EF reproduces these different 21-cm histories, qualitatively. The global-signal predictions from the EF and \textit{DarkHistory} are nearly indistinguishable by eye for the representative examples. We also confirm that throughout the parameter space explored in this work, the corresponding power spectra also generally agree at the $\lesssim10$ per cent level or better over the redshifts carrying most of the signal, comparable to the intrinsic modelling accuracy typically associated with semi-numerical 21-cm calculations \citep{Mesinger2010, Zahn_2011}. Larger fractional differences can occur where either observable passes close to zero, where the fractional residual becomes poorly behaved despite a small absolute difference such as the case of the global signal $\delta T_{b}$.

These tests demonstrate two distinct aspects of the EF. First, the chosen parameterization is sufficiently flexible to approximate the range of smooth deposition histories generated by DM decay into $e^-e^+$ over the mass range considered here. Second, and more importantly for our inference, the remaining differences are generally small once propagated to the 21-cm observables. In the remainder of this work, we use the EF to infer the amplitude and redshift evolution of additional heating directly from the 21-cm signal before mapping those constraints back onto the specific DM models.

\section{Inferring exotic heating from the 21-cm signal}
\label{sec:inference}

\begin{figure*}
	\includegraphics[width=0.86\textwidth]{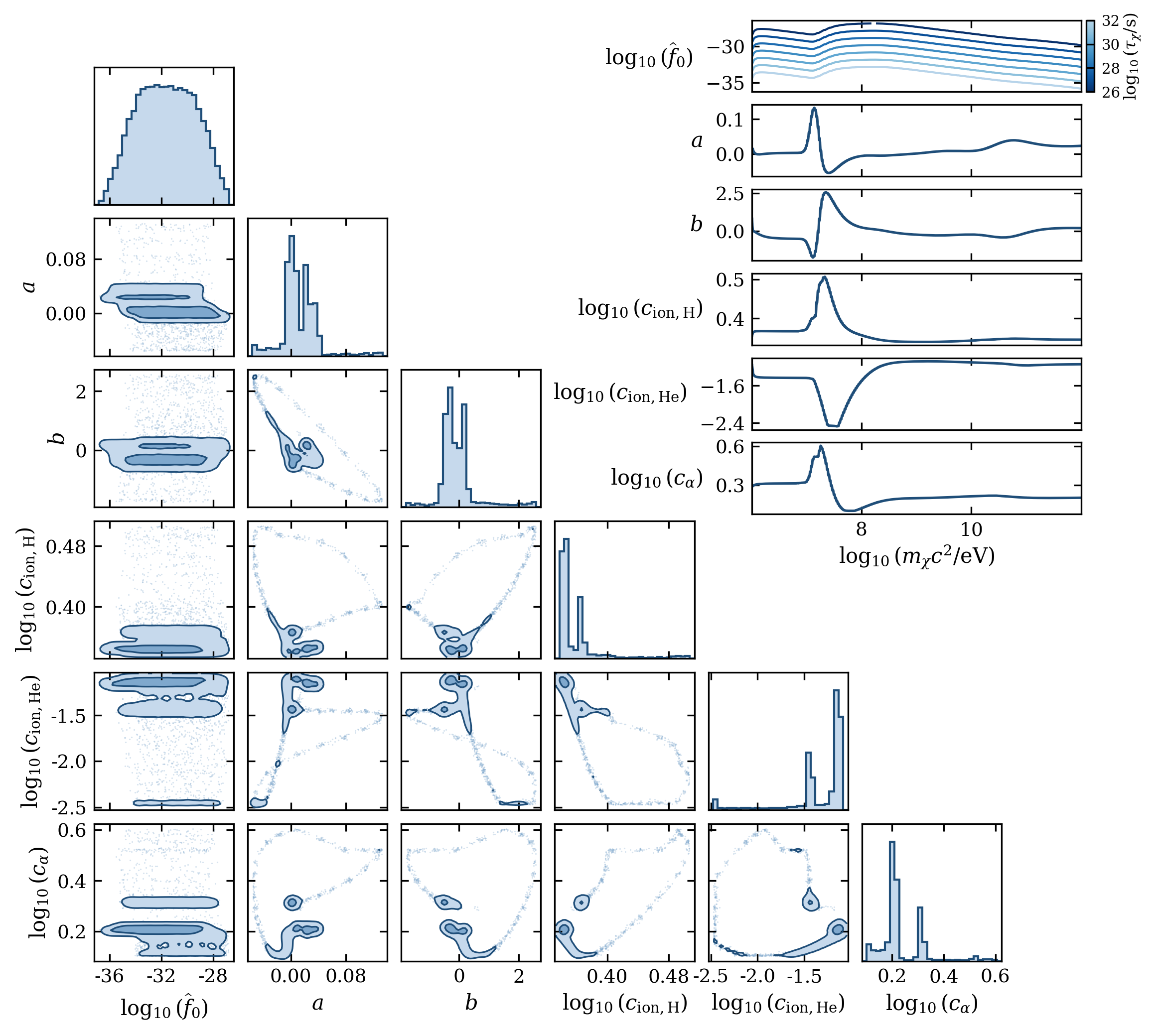}
    \caption{Construction of the physically motivated prior for the six EF parameters for DM decay into $e^-e^+$ pairs. \textit{Right:} EF parameters obtained by fitting the \textit{DarkHistory} deposition histories with equation~\eqref{eq:3.1} as a function of DM particle mass; the smoothed interpolation shown here is used when constructing the prior. \textit{Left:} the resulting six-dimensional EF distribution obtained by sampling $(m_\chi, \tau_{\chi})$ uniformly over $10^{6} - 10^{12}$~${\rm eV}/c^2$ and $10^{26} - 10^{33}$~s in logarithmic scale, mapping each realization through \textit{DarkHistory}, and fitting the corresponding EF parameters of equation~\eqref{eq:3.1}. We model this distribution with a KDE and use it as the correlated prior for SBI.}
    \label{fig:DH_prior}
\end{figure*}

Having proposed an effective description of exotic energy deposition, we now turn to the inverse problem: determining what aspects of this heating history can be constrained from the 21-cm signal. The forward model depends jointly on the EF parameters of equation ~(\ref{eq:thetaEF}) and on the astrophysical parameters governing the conventional galaxy-driven 21-cm signal. Recovering the exotic contribution therefore requires exploring a high-dimensional parameter space in which different heating mechanisms can produce partially degenerate observables. We address this problem using simulation-based inference
\citep[SBI; see 
also][]{Alsing_2019,Cranmer2020, Zhao_2022, Saxena_2023,
Prelogovi_2023, Schosser:2024aic, Decant:2024bpg}.

Before describing the inference machinery, we first define the parameter space over which the EF is explored. 

\subsection{Defining the effective-model parameter space}
\label{sec:ef_prior}

The effective model introduced in Section~\ref{sec:model} describes the exotic heating history directly through six parameters. However, for a specified particle models, these parameters are not expected to vary independently. In particular, for DM decay into $e^-e^+$, the amplitude and redshift evolution of the heating efficiency, together with the relative energy deposited into ionization and excitation, are jointly determined by the underlying particle mass, lifetime, and injection channel. 

To explore this, we first draw the underlying particle mass and lifetime independently from broad uninformative, log-uniform distributions of 
$\log_{10}\left(m_{\chi}c^2/{\rm eV}\right)\sim \mathcal{U}(6,12)$ and 
$\log_{10}\left(\tau_{\chi}/s\right)\sim \mathcal{U}(26, 33)$. The range is motivated by existing constraints from CMB measurements \citep{Slatyer_2017, Capozzi_2023} and Ly$\alpha$ observations \citep{Liu_2021}, which exclude lifetimes $\tau_\chi\lesssim10^{25}$~s for the relevant DM masses when assuming decays to $e^+e^-$. Forecasts from HERA further indicate sensitivity to lifetimes of order $\sim 10^{26}$~s \citep{Facchinetti_2024, Sun2023}. For each pair $(m_{\chi},\tau_{\chi})$, we calculate the corresponding deposition history with \textit{DarkHistory} and fit it using the effective model of equation~\eqref{eq:3.1} through least squares. This maps each sampled physical model onto the six EF parameters $(m_{\chi},\tau_{\chi})
\longrightarrow\boldsymbol{\theta}_{\rm EF}$. We estimate the joint probability density of $\boldsymbol{\theta}_{\rm EF}$ using a kernel density estimator (KDE) and show the distribution in Figure~\ref{fig:DH_prior}. We see the resulting samples occupy a strongly correlated and non-uniform region of the EF parameter space.

In this work, we choose to incorporate these physically motivated correlations into the prior used to generate the SBI training set. This construction means that the EF prior is ultimately conditioned on both the adopted priors on $m_{\chi}$ and $\tau_{\chi}$ and on the assumed DM scenario, DM decay into $e^-e^+$, used to generate the \textit{DarkHistory} deposition histories. In particular, uniform sampling in $\log m_{\chi}$ and $\log\tau_{\chi}$ does not translate into a uniform distribution in EF space because the mapping from particle parameters to the deposition history is highly non-linear. The resulting prior should therefore be viewed as a physically informed choice for the present analysis, rather than a model-independent prior over all possible exotic heating histories.\footnote{An alternative and more model-agnostic approach would be to adopt broad independent priors directly on the six EF parameters $\boldsymbol{\theta}_{\rm EF}$. Such a prior would avoid inheriting assumptions from the particular class of particle models used below, at the cost of exploring a substantially larger space of phenomenological heating histories, including combinations of $\boldsymbol{\theta}_{\rm EF}$ that do not correspond to any particle-physics scenario captured by \textit{DarkHistory}, and of requiring correspondingly more simulations to train the SBI. Comparing the two choices would provide a useful test of the prior dependence of the inferred heating constraints.}

\subsection{Astrophysical parameter space} \label{sec:astro_prior} 

We model the conventional astrophysical contribution using the galaxy prescription implemented in \textit{exo21cmFAST} and introduced by \cite{Park2018}, where the properties of star-forming galaxies are described through scaling relations with their host halo mass. We restrict our analysis to atomic-cooling galaxies (ACGs), whose primary stellar populations are Population II stars. The same framework can be extended to include the contribution from molecular-cooling galaxies (MCGs) hosting Population III stars. Since MCGs form in lower-mass halos and can become important at earlier times, their inclusion would extend the astrophysical contribution to higher redshifts where exotic heating may also be relevant \citep{Qin2021, Munoz2022,Sun2023,Facchinetti_2024, Ventura2024}. Modeling this additional population would substantially increase the dimensionality of the inference so we defer it to future work. With ACGs only, the astrophysical model has an eight-dimensional parameter space, 
\begin{equation}
    \boldsymbol{\theta}_{\rm gal}\equiv\left( f_{*, 10}, \, \alpha_{*}, \, M_{\rm turn}, \, t_{*}, \, f_{ \rm esc, 10}, \, \alpha_{\rm esc}, \, L_{\rm X}, \, E_{0} \right)\,.
    \label{eq:thetagal}
\end{equation}

The first four regulate the abundance and star-formation activity of galaxies, the subsequent two describe the escape of ionizing radiation, and the final two determine the X-ray emission that drives heating of the neutral gas. We refer the reader to \citet{Park2018} for a detailed description of these parameters and their implementation. In this work, we adopt the posterior obtained by \citet{Qin_2025} for their \textit{Constant\_fesc} model, which jointly constrains $\left( f_{*, 10}, \, \alpha_{*}, \, M_{\rm turn}, \, t_{*}, \, f_{ \rm esc, 10}, \, \alpha_{\rm esc} \right)$ using high-redshift galaxy UV luminosity functions \citep{Bouwens2015, Bouwens2016, Oesch2018}, the CMB Thomson-scatter optical depth \citep{Planck2020, qin2020}, and the XQR-30+ Ly$\alpha$ forest measurements \citep{Bosman2021}. This posterior serves as an informative prior that restricts the astrophysical parameters to the region allowed by current observations. Since it was obtained without exotic energy injection, adopting it here assumes that DM decay does not significantly alter these observables, which we expect to hold for the lifetimes considered in this work\footnote{The observed UV luminosity functions trace relatively bright galaxies hosted by massive haloes, whereas IGM heating mainly suppresses star formation in low-mass haloes \citep{Sobacchi_2013}; the modest additional heating from DM decay should therefore leave these galaxies largely unaffected. DM energy injection can also modify star formation in the first, MCGs \citep{QinW2024}, an effect not included here, as in \citet{Facchinetti_2024}. Lifetimes above current CMB and Ly$\alpha$ limits \citep{Slatyer_2017, Liu_2021} produce only small changes to the optical
depth and the Ly$\alpha$ forest observations.}. Following the same procedure used for the EF prior in Section~\ref{sec:ef_prior}, we fit these posterior samples from \citet{Qin_2025} with a KDE. We then use this density and assume uniform distribution for $\left(\log_{10}L_{\rm X}, \, E_{0} \right)$ as the prior from which the astrophysical parameters are drawn during SBI training. 

It is worth noting that, of these parameters, $L_{\rm X}$ is most directly degenerate with the exotic-heating contribution, since both increase the kinetic temperature of the IGM during Cosmic Dawn, \citep[see
also][]{Facchinetti_2024}. In this work, we define two representative astrophysical configurations for our mock observations: we refer to a model with $L_{\rm X}=10^{38.5}\ {\rm erg}\ {\rm s}^{-1}\ {\rm M}_\odot^{-1}\ {\rm yr}$ as the \emph{weak galaxy-contribution} (WGC) scenario, and one with $10^{40.5}\ {\rm erg}\ {\rm s}^{-1}\ {\rm M}_\odot^{-1}\ {\rm yr}$ as the \emph{strong galaxy-contribution} (SGC) scenario \footnote{The WGC value is chosen to be low so that the exotic contribution dominates the thermal evolution of the IGM, providing a favourable case for assessing the sensitivity of our framework. It lies below the lower limit $L_X\geq10^{39.9} \ {\rm erg}\ {\rm s}^{-1}\ {\rm M}_\odot^{-1}\ {\rm yr}$ inferred from HERA Phase I \citep{TheHERACollaboration2022,2023HERA}, although that limit assumes galaxies to be the only source of early heating (see \citealp{Agius2025}). The SGC value lies within the currently allowed range and corresponds to the fiducial value of \cite{Park2018}, based on the X-ray binary models of \cite{Fragos_2013} and observations of local star-forming galaxies \citep{Mineo2012}.}. Note that the remaining astrophysical parameters are held fixed between these two configurations (see Table \ref{tab:mock_models}), following \citet{Qin_2025}. The WGC case leaves a larger fraction of the thermal evolution available to an exotic contribution, whereas in the SGC case the same exotic heating is more strongly degenerate with the galaxy-driven background. However, this degeneracy is not complete as galactic X-ray heating traces 
the spatially clustered source population whereas the exotic contribution explored here is spatially averaged. 
The remaining galaxy parameters also modify the timing and amplitude of the Ly$\alpha$, X-ray, and ionizing backgrounds and can therefore correlate indirectly with the inferred exotic heating history.

\begin{table}
\centering
\caption{
Parameters defining the mock observations used for validation.
The upper subtable gives the weak (WGC) and strong (SGC) galaxy-heating scenarios, which share most galaxy parameters except for their X-ray luminosity per unit star formation.
The lower subtable summarizes the two families of injected DM-decay models used to test recovery of the heating amplitude and redshift dependence in Sec.~\ref{sec:mock_validation}.}

\label{tab:mock_models}

\begin{tabular}{lcc}
\hline
\multicolumn{3}{c}{\textbf{Galaxy contribution}} \\
\hline
Parameter & WGC & SGC \\
\hline
$\log_{10}(f_{\star,10})$
& \multicolumn{2}{c}{$-1.41$} \\

$\alpha_{\star}^{\rm II}$
& \multicolumn{2}{c}{$0.5$} \\

$\log_{10}(M_{\rm turn}\,[{\rm M}_\odot])$
& \multicolumn{2}{c}{$8.4$} \\

$t_{\star}$
& \multicolumn{2}{c}{$0.34$} \\

$\log_{10}(f_{\rm esc,10})$
& \multicolumn{2}{c}{$-1.1$} \\

$\alpha_{\rm esc}$
& \multicolumn{2}{c}{$-0.45$} \\

$E_0\,[{\rm keV}]$
& \multicolumn{2}{c}{$0.5$} \\

$\log_{10}(L_X\,[{\rm erg}\ {\rm s}^{-1}\ {\rm M}_\odot^{-1}\ {\rm yr}])$
& $38.5$
& $40.5$ \\

\hline
\end{tabular}

\vspace{0.6em}

\begin{tabular}{lcc}
\hline
\multicolumn{3}{c}{\textbf{Dark-matter contribution}} \\
\hline
Parameter & Vary heating amplitude & Vary heating-history shape \\
\hline
$\log_{10}(m_\chi c^{2}/{\rm eV})$
& 6.2
& 6.2 - 9.5 \\

$\log_{10}(\tau_{\chi} /{\rm s})$
& 26.4 - 27.9
& 26.4 - 27.2  \\

\hline
\end{tabular}
\end{table}

\subsection{Simulation-based inference and training setup}
\label{sec:sbi}

With the effective exotic and astrophysical parameter spaces defined above, we infer their joint contribution to the 21-cm signal using simulation-based inference (SBI). Rather than constructing an explicit likelihood for the 21-cm power spectrum, SBI learns the statistical relation between the model parameters and observables from a large ensemble of forward simulations. This is particularly useful here because of the dependence of the 21-cm signal on the 14 model parameters is highly non-linear, while variations in the cosmological realization (i.e., cosmic variance) and instrumental noise can be incorporated directly when constructing the simulated data.

An additional advantage is that SBI can be amortized: in the non-sequential implementation adopted here, once the network has been trained, the same inference model can be applied rapidly to many different observations without repeating the expensive forward simulations or retraining. This is especially valuable for the present study, where we perform inference for a large suite of mock observations spanning different DM masses, lifetimes, astrophysical heating scenarios and instrumental sensitivities in order to determine whether upcoming 21-cm experiments can constrain, detect or characterized an exotic DM contribution.

Our SBI pipeline consists of three main steps. We first draw model parameters from the prior defined in the previous sections and generate the corresponding 21-cm power spectra with \textit{exo21cmFAST}. We then convert these theoretical predictions into mock observations by adding the expected instrumental noise. Finally, we use these simulated parameter-observable pairs to train a neural radio estimator. We describe each step below. 

\subsubsection{Forward simulations}\label{sec:sbi_simulations}

\begin{figure*}
	\includegraphics[width=\textwidth]{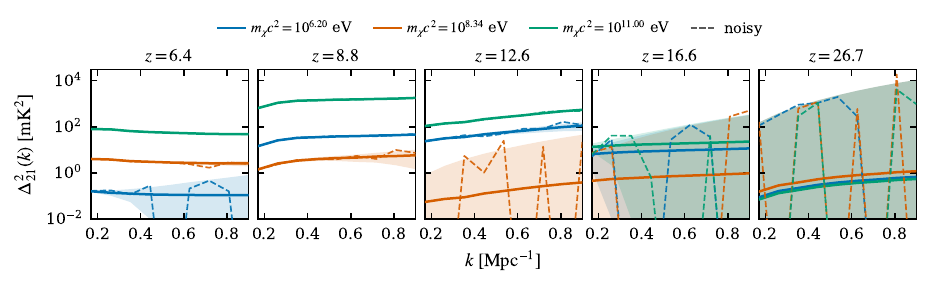}
    \caption{Examples of noiseless and noisy 21-cm power spectra for three representative mock models at $6\lesssim z\lesssim30$. Solid curves show the underlying \textit{exo21cmFAST} predictions of the noiseless power, while dashed curves show one individual noisy realization after adding the expected {\it SKA}-Low AA4 thermal noise for a total integration time of $1080$~h. The shaded regions indicate the corresponding $1\sigma$ uncertainty. At low redshift the noisy spectra closely follow the underlying signal, whereas the measurement becomes progressively noise dominated towards higher redshifts. In this regime, individual power-spectrum estimates can fluctuate below zero before the sign-preserving transformation described in equation~\eqref{eq:asinh_ps} is applied.
}
    \label{fig:figure2}
\end{figure*}

Our full model contains 14 free parameters, $\boldsymbol{\theta} = \left\{\boldsymbol{\theta}_{\rm EF}, \boldsymbol{\theta}_{\rm gal}\right\}$ where the six-dimensional vector $\boldsymbol{\theta}_{\rm EF}$ describes the exotic contribution and the eight-dimensional vector $\boldsymbol{\theta}_{\rm gal}$ describes the conventional astrophysical contribution. We construct the SBI training set by drawing parameter realizations from the priors described in Sections~\ref{sec:ef_prior} and~\ref{sec:astro_prior}. For each realization of $\boldsymbol{\theta}$, we use \textit{exo21cmFAST} to evolve the thermal and ionization state of the IGM and generate the corresponding 21-cm lightcone. From this lightcone, we calculate the dimensionless 21-cm power spectrum, $\boldsymbol{\theta}\longrightarrow\Delta^2_{21}(k,z)$, which forms the basis of our inference. 

In total, we generate 500,000 simulations with a box size of 250 Mpc and a cell number of $128^3$. Each realization was initialized with an independent random seed in order to capture the stochasticity associated with the underlying cosmological density field. For each simulation, we compute the power spectrum over the redshift range of $5 \lesssim z \lesssim 35$ and spatial range of $0.17 \leq k/\mathrm{Mpc}^{-1} \leq 1.0$, see Table~\ref{tab:zbins}. The largest spatial scales are excluded to avoid relying on modes most susceptible to foreground contamination while the upper $k$ limit avoids scales that become increasingly sensitive to the finite numerical resolution of the simulations and the thermal noise of the instrument. For simplicity, the power spectra across redshift and wavenumber are concatenated into a single data vector, therefore retaining both the temporal and scale dependence of the 21-cm signal.

\subsubsection{Instrumental noise and data representation}\label{sec:sbi_noise}

To connect the simulated power spectra to realistic observations, we include the expected sensitivity of \textit{SKA}-Low. We calculate the thermal-noise contribution using  \textit{21cmSense}\footnote{\url{https://github.com/rasg-affiliates/21cmSense}} \citep{Pober2013, Pober2014} for the \textit{SKA}-Low AA4 configuration and consider total integration of 1080~h (corresponding to six hours per night over 180 days) and another with 10800~h\footnote{Our fiducial case, 1080~h, corresponds to the deep tier of the planned SKA-Low EoR/CD survey, while an optimistic integration of 10800~h, 
illustrates how the constraints improve with longer integration and/or an improvement in sensitivity expected for SKA-II \citep{Koopmans_2015}.}. For each forward simulation, an independent realization of the instrumental noise is added as a function of redshift and wavenumber before the power spectrum is passed to the inference network (see also other approaches by \citealt{Saxena_2023} and \citealt{Decant:2024bpg} where noiseless power spectra are reused). The training distribution therefore includes both variations in the astrophysical and exotic parameters and statistical fluctuations associated with the measurements. 

An important practical issue for SBI training arises because a noisy estimator of the power spectrum that spans order of magnitude is not required to be positive. The sensitivity calculated by \textit{21cmSense} represents the uncertainty on the estimated power spectrum, which we model by adding to the simulated signal a Gaussian fluctuation with zero mean and the corresponding standard deviation. Although the underlying power spectrum is non-negative, a downward fluctuation larger than the signal then produces a negative estimate, particularly in noise-dominated $k$ bins towards high redshifts. Such negative estimates also arise in observational analyses that cross-correlate data sets with independent noise realizations, for which the estimated power fluctuates around zero in noise-dominated bins \citep{Dillon_2015}. These negative values prevent the direct use of $\log_{10} \Delta^2_{21}$, despite a logarithmic representation otherwise being desirable given the large dynamic range of the signal. Figure \ref{fig:figure2} illustrates this for three representative mock models at several redshifts. At relatively low redshift, where the thermal noise is small compared with the intrinsic 21-cm power, the noisy realizations closely follow the underlying noiseless spectra. The differences grow rapidly towards higher redshifts as the sensitivity of the instrument decreases. By $z\gtrsim15$, individual $k$ bins can be strongly noise dominated, producing large excursions from the underlying signal and, before transformation, negative power. At the highest redshifts shown, the measurement therefore carries little information about the intrinsic power spectrum for a 1080~h integration. 

In this work, we adopt a sign-preserving transformation of the noisy power spectra,
\begin{equation}
    \widetilde{\Delta}^{2}_{21} = \log_{10}  \left(\sqrt{(\Delta^{2}_{21})^{2} +1} + \Delta^{2}_{21} \right) \,,
   \label{eq:asinh_ps}
\end{equation}
where $\Delta^{2}_{21}$ denotes the noisy power spectrum. This transformation therefore compresses the dynamic range of both large positive and large negative values, while retaining the information carried by negative noise fluctuations. Previous studies used the noisy power spectra directly, without compressing their dynamic range \citep{Saxena_2023}, or drew the noise from a Gaussian truncated at zero to enforce positive values \citep{Decant:2024bpg}; in our tests, preserving the sign leads to similar overall constraints, but reduces the bias in the noise-dominated bins at high redshift. The resulting transformed noisy power spectra constitute the observable vectors, $\mathbf{x}$, used for SBI.

\subsubsection{Neural ratio estimation}\label{sec:NRE}

The mapping between the 14 model parameters and the noisy 21-cm power spectrum is highly non-linear, and constructing an explicit likelihood that captures the combined effects of parameter degeneracies, the cosmological realization, and instrumental noise is challenging. In this work, we use the \textit{Swyft}\footnote{\url{https://github.com/undark-lab/swyft}} framework \citep{Miller:2022shs} to perform neural ratio estimation \citep{Miller:2021hys, Cole_2022}.

Given a set of simulated parameter--observable pairs from the prior, the neural network learns the likelihood-to-evidence ratio, $r(\mathbf{x}, \boldsymbol{\theta}) \equiv \frac{p(\boldsymbol{\theta}|\mathbf{x})}{p(\boldsymbol{\theta})} = \frac{p(\mathbf{x}|\boldsymbol{\theta})}{p(\mathbf{x})}=\frac{p(\mathbf{x}, \boldsymbol{\theta})}{p(\mathbf{x})p(\boldsymbol{\theta})}$ where $\mathbf{x}$ denotes the 21-cm power-spectrum data vector and  $\boldsymbol{\theta}$ is our 14-dimensional parameters while $p(\boldsymbol{\theta}|\mathbf{x}),p(\boldsymbol{\theta}), p(\mathbf{x}) $, $p(\mathbf{x}|\boldsymbol{\theta})$ and $p(\mathbf{x}, \boldsymbol{\theta})$ denote the posterior, the prior, the evidence,  the likelihood, and the joined joint distribution of the data and the parameter,  respectively. The posterior for an observed data vector $\mathbf{x}_{\rm obs}$ is then obtained through $p(\boldsymbol{\theta}|\mathbf{x}_{\rm obs})=r(\mathbf{x}_{\rm obs}, \boldsymbol{\theta})p(\boldsymbol{\theta})$. In practice, the density ratio is learned as a binary-classification problem with the network trained to distinguish parameter--observable pairs sampled jointly from $p(\mathbf{x}, \boldsymbol{\theta})$ or from pairs constructed by independently sampling from $p(\mathbf{x})p(\boldsymbol{\theta})$. The main computational cost is therefore concentrated in generating the training simulations and optimizing the neural network. Once trained, the ratio estimator can be evaluated efficiently for different real or mock observations without rerunning the forward model. 

Rather than attempting to reconstruct the complete 14-dimensional joint posterior, we train \textit{Swyft} to estimate one- and two-dimensional marginal likelihood-to-evidence ratios. The one-dimensional marginals provide constraints on individual parameters, while the two-dimensional marginals retain the principal pairwise degeneracies between the exotic and astrophysical components and among themselves. In particular, they allow us to examine the degeneracy between the EF parameters and the galaxy parameters controlling the thermal history, such as $\widehat{f}_0$ and $L_X$.

The ratio estimator is implemented as a fully connected neural network with four hidden blocks of 128 units each. We optimize the network using Adam with a batch size of 200 and an initial learning rate of $10^{-3}$, which is decreased whenever the validation loss has not improved for 15 consecutive epochs, down to a minimum of $10^{-6}$. We monitor the loss on an independent validation set throughout training to assess convergence and identify overfitting. We stop the training after 226 and 343 epochs for the 1080~h and 10800~h networks, respectively, when the validation loss reaches a plateau ($\mathcal{L}_{\rm val} \simeq -36.7,$ and $-50.04$) and present the convergence tests in Appendix \ref{sec:convergence}.

\subsection{Mock Observations and validation}\label{sec:mock_validation}

Before applying the inference framework to derive constraints on exotic heating, we first test whether it can recover known heating histories from mock 21-cm observations. These tests are intended to probe the complete inference pipeline rather than only the performance of the neural network. In particular, they test the combined effects of the effective description of the exotic contribution, degeneracies with the astrophysical model, sample variance, instrumental noise, and the finite information content of the 21-cm power spectrum.

\subsubsection{Mock observations}\label{sec:mock_construction}

We construct a set of representative mock observations spanning qualitatively different regimes of exotic heating. For each mock, we specify an underlying DM model, calculate its deposition history $f_{c}(z)$ with \textit{DarkHistory}, and propagate this history through \textit{exo21cmFAST} together with a chosen set of astrophysical parameters. We then apply the same procedure described in Section~\ref{sec:sbi_noise}: an independent realization of the expected \textit{SKA}-Low thermal noise is added to each 21-cm power spectrum, and the result is transformed using equation~\eqref{eq:asinh_ps}. Subsequently, each mock is finally passed to the network described in Section~\ref{sec:NRE}. Importantly, while the exotic contribution in the mocks is generated from the full \textit{DarkHistory} calculation, the subsequent inference of the heating history is nevertheless performed using the EF. This provides an end-to-end test of whether the effective description introduced in Section~\ref{sec:model} retains sufficient information to recover a physically generated heating history at the level of the 21-cm observable.

We consider mocks covering a range of DM heating strengths, from cases in which the exotic contribution produces a clear modification to the thermal history to cases in which its effect is small compared with the conventional astrophysical contribution. We additionally vary the underlying astrophysical model in order to assess the impact of degeneracies with galaxy-driven heating. Table \ref{tab:mock_models} summarizes the mocks definitions including the adopted ($m_\chi, \tau_{\chi}$) values and the corresponding weak and strong galaxy heating configurations.

\subsubsection{Recovery of the exotic-heating amplitude}

\begin{figure}
	\includegraphics[width=\columnwidth]{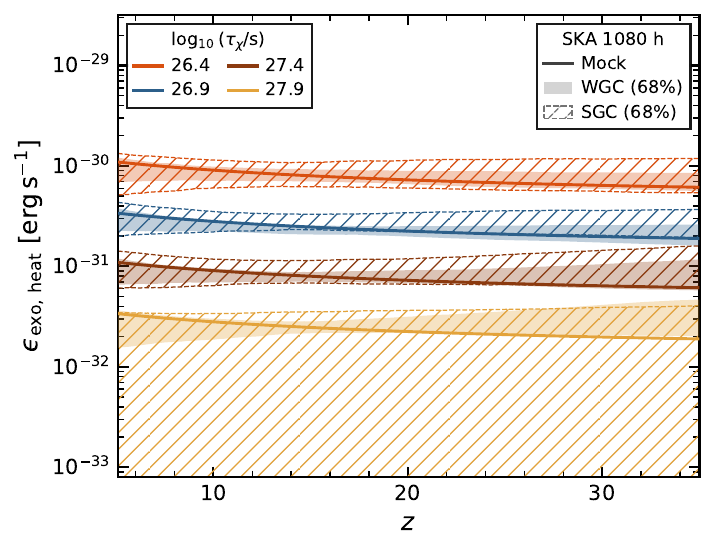}
    \caption{Recovery of the exotic-heating amplitude for the \textit{DarkHistory} mock models listed in Table~\ref{tab:mock_models}. The DM particle mass is fixed at $m_{\chi}= 10^{6.2}$~eV/$c^2$  while the lifetime is varied to produce four different amplitudes, $\tau_{\chi} = 10^{26.4}, 10^{26.9}, 10^{27.4}$ and $10^{27.9}$s. Solid curves show the underlying \textit{DarkHistory} heating histories used to generate the mock 21-cm observations. The shaded regions indicate the corresponding 68\% posterior credible intervals reconstructed with the EF for the weak (WGC; solid) and strong (SGC; hatched) galaxy-contribution scenarios. Results are shown for an \textit{SKA}-Low integration time of \(1080\,\mathrm{h}\). The comparison tests how the recoverability of the exotic contribution changes as its amplitude decreases relative to the conventional astrophysical heating.
}
    \label{fig:fheat_amplitude}
\end{figure}

For each mock observation, we apply the trained \textit{Swyft} network to obtain marginalized posterior distributions for the EF and astrophysical parameters. Since the individual EF parameters are primarily a representation of the deposition history, our main validation quantity is the reconstructed heating rate itself. We therefore propagate posterior samples of $(\widehat{f}_0, a, b)$ through equation~\eqref{eq:3.1} and compare the resulting  $\epsilon_{\rm exo,\,heat}$ distribution with the \textit{DarkHistory} result used to generate the mock.

We first consider how well the overall amplitude of the exotic heating history can be recovered. For this test, we fix the DM particle mass and hence approximately the redshift dependence of the deposition history, while varying the lifetime to generate four amplitudes within the range listed in Table~\ref{tab:mock_models}. Figure~\ref{fig:fheat_amplitude} compares the \textit{DarkHistory} heating histories with the corresponding posterior reconstructions obtained from the mock 21-cm power spectra, for both the weak- and strong-galaxy-contribution scenarios. 

The heating amplitude is recovered well over most of the range explored. For the larger exotic contributions, $\log_{10}(\tau_{\chi} /{\rm s}) = 26.4$ and 26.9, the reconstructed histories closely track the injected models and the posterior intervals remain narrow for both galaxy history. In these cases, the additional heating produces a sufficiently strong imprint on the 21-cm power spectrum that it can be distinguished from variations in the conventional astrophysical contribution.

\begin{figure*}
	\includegraphics[width=0.88\textwidth]{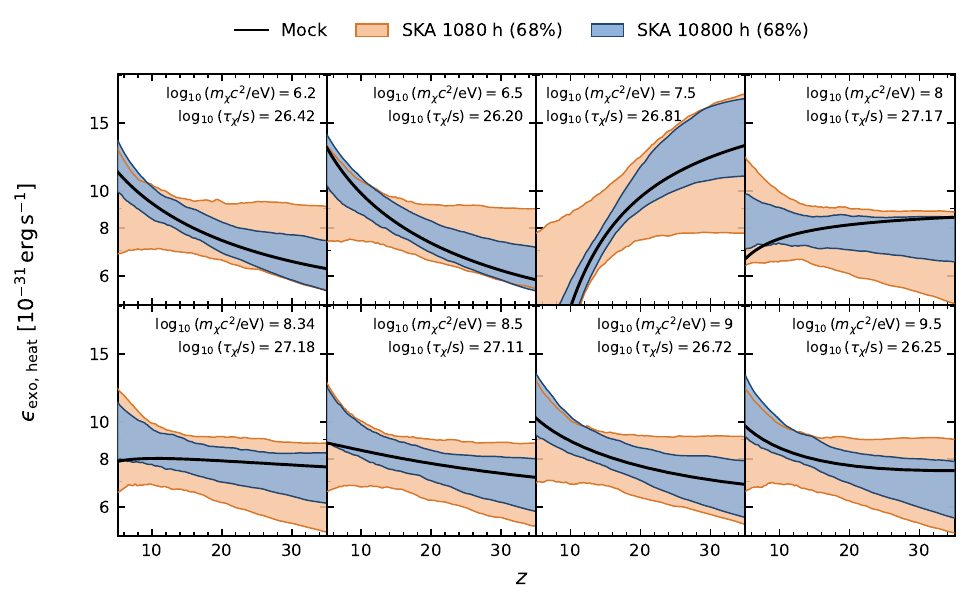}
    \caption{Recovery of the mass-dependent shape of the heating history under the weak galaxy-contribution scenario. Each panel corresponds to a different mock DM mass, while the amplitude is fixed around \(\epsilon_{\rm exo,heat}(z_{0}=15)\simeq 8 \times 10^{-31}\) erg s$^{-1}$. The black curves show the true heating histories used to generate the mock data, while the orange and blue shaded regions represent the 68\% SBI posterior credible intervals for SKA integration times of \(1080\,\mathrm{h}\) and \(10800\,\mathrm{h}\), respectively.}
    \label{fig:fheat_shape}
\end{figure*}

As shown in Fig.~\ref{fig:fheat_amplitude}, the constraints progressively weaken as the exotic contribution is reduced. This behavior is particularly apparent for the strong-galaxy-contribution (SGC) scenario, where the larger X-ray heating reduces the relative importance of the DM contribution and increases the degeneracy between the two heating sources. The weak-galaxy-contribution (WGC) case generally provides tighter constraints, since a larger fraction of the total thermal evolution is then associated with the exotic component. Nevertheless, the injected amplitude remains reasonably well recovered down to $\log_{10}(\tau_{\chi} /{\rm s})= 27.4$ for the mock configurations considered here. 

For the weakest injected heating amplitude, $\log_{10}(\tau_{\chi} /{\rm s})= 27.9$, the posterior broadens substantially, especially in the SGC case where practically only an upper limit of DM contribution is obtained. Here the exotic contribution produces only a small perturbation to the 21-cm signal compared with the astrophysical heating and observational uncertainty, so the data contain much less information about its amplitude. This transition from a well-recovered amplitude to a weakly constrained contribution illustrates that the sensitivity is controlled primarily by the relative importance of exotic and astrophysical heating, rather than by the exotic contribution alone. 

Overall, these tests show that the SBI framework can recover the normalization of the effective heating history when the exotic contribution is relevant to the thermal evolution of the IGM. For the DM mass considered here, this holds up to lifetimes of $\tau_\chi \approx 10^{27.4}$\,s for both galaxy history, when considering 1080 h of observation, about two orders of magnitude beyond current CMB and Ly$\alpha$ limits. The recovery becomes progressively less informative as the DM heating weakens or the galaxy contribution increases. We next ask the more demanding question of whether the 21-cm power spectrum can also constrain the \emph{shape} of the heating history when its overall amplitude is fixed.

\subsubsection{Recovery of the exotic-heating shape}

We next test whether the 21-cm power spectrum can recover the redshift dependence of the exotic heating history, rather than only its overall normalization. For these mocks, we vary the DM particle mass while adjusting the lifetime such that the heating rate at the pivot redshift of the EF, $z_{0} = 15$, is fixed at approximately $\epsilon_{\rm exo,\, heat} \simeq 8 \times 10^{-31}$ erg s$^{-1}$. The resulting \textit{DarkHistory} models therefore have comparable heating amplitudes around the pivot redshift but exhibit different redshift evolution, as shown by the black curves in Fig.~\ref{fig:fheat_shape}. For this shape-recovery test, we focus on the weak-galaxy-contribution scenario, where the exotic component is less strongly obscured by astrophysical X-ray heating and the sensitivity to differences in the heating history is therefore important.

Recovering this shape is considerably more challenging than recovering the amplitude. For the $1080$-h observations, the posterior intervals are generally broad and often admit a wide range of redshift evolution even though the overall level of heating is constrained. This is particularly clear for models whose deposition histories evolve only gradually across the redshift range probed by the 21-cm signal. In these cases, relatively small changes in the heating history can be partially compensated by the astrophysical parameters, while the decreasing sensitivity at high redshift further limits the information available to constrain the slope.

An additional limitation arises because different DM masses can produce very similar deposition histories over the redshift range to which the 21-cm signal is most sensitive. This is evident, for example, among several models in Fig.~\ref{fig:fheat_shape}, whose heating histories have nearly the same overall shape once their amplitudes are matched. These models are therefore intrinsically degenerate at the level of the effective heating history: even a precise reconstruction of $\epsilon_{\rm exo,\,heat}(z)$ would not uniquely identify the underlying particle mass if multiple masses map onto sufficiently similar histories.

The recovery would improve substantially for the $10800$-h observations. The posterior intervals narrow and more closely follow the injected \textit{DarkHistory} histories across much of the mass range. The improvement is especially apparent for models with stronger redshift evolution, where the characteristic change in the heating history produces a more distinctive evolution of the 21-cm power spectrum. Nevertheless, even with the longer integration time, the shape is generally less tightly constrained than the overall amplitude.

\begin{figure*}
	\includegraphics[width=\textwidth]{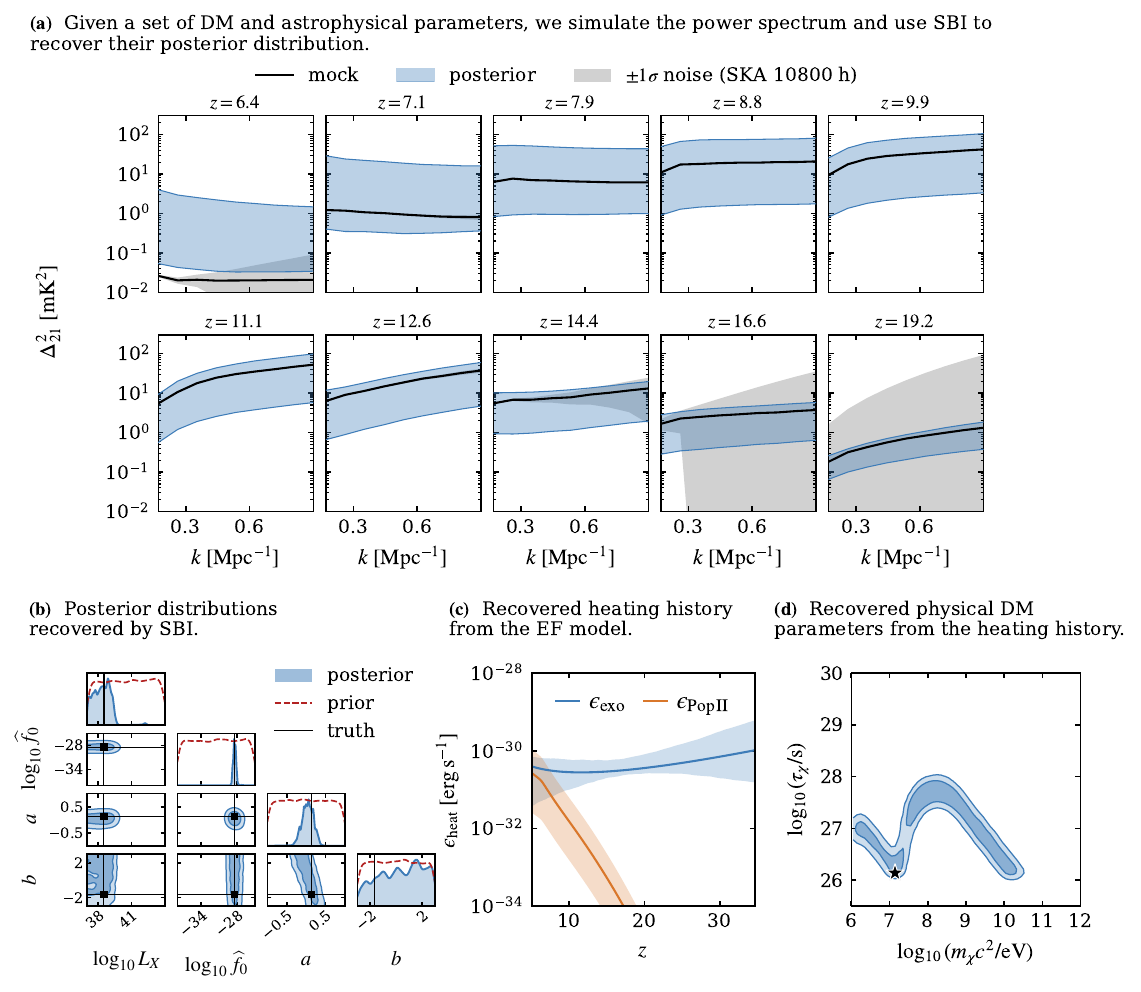}
    \caption{End-to-end demonstration of our inference pipeline for a representative mock observation in the WGC scenario, using uniform priors on the EF parameters and an \textit{SKA}-Low integration time of \(10800\,\mathrm{h}\). (a) Mock (noiseless) 21-cm PS at different redshifts (black), together with the \(16\)th–\(84\)th percentile posterior-predictive intervals (blue) and the corresponding \(1\sigma\) instrumental noise regions (gray). (b) Joint posterior distributions of the EF and galaxy parameters recovered with SBI (blue), compared with the adopted uniform priors (red dashed). (c) Posterior reconstruction of the heating history, with the blue curve showing the true mock history computed using EF model and orange indicating the galaxy contribution. (d) Joint posterior distribution of the physical DM mass and lifetime obtained by mapping the recovered heating history onto the corresponding model of DM decay into $e^-e^+$. The star marks the DM parameters corresponding to the injected EF parameters.}
    \label{fig:diagram}
\end{figure*}

These results highlight an important distinction between detecting an additional source of heating and determining its physical origin. The total amount of exotic heating can leave a strong imprint on the thermal state of the IGM and is therefore comparatively straightforward to constrain. Distinguishing between particle models with similar amplitudes instead relies on measuring differences in the redshift evolution of that heating, and becomes fundamentally difficult when different particle masses generate nearly indistinguishable deposition histories. The latter requires considerably higher signal-to-noise and remains sensitive to degeneracies with both the astrophysical contribution and the mapping from particle properties to the effective heating history.

\subsection{End-to-end demonstration}
\label{sec:end-to-end-red}
Having validated the recovery of the effective heating history, we conclude this section by illustrating the complete inference workflow in Fig.~\ref{fig:diagram}. To keep this illustration simple, we use here a simplified SBI network with two hidden layers on a reduced four-dimensional parameter space, 
\begin{equation}
\boldsymbol{\theta}\equiv\left(L_{\rm X}, \widehat{f}_0, a, b\right)\,,
\label{eq:uni_prior}
\end{equation}
with broad uniform priors and the remaining parameters fixed to the values in Table~\ref{tab:mock_models}.  More precisely, we adopt uniform priors over the ranges $\log_{10}(L_{\rm X})\in[37, 44]$, $\log_{10}(\widehat{f}_{0})\in[-38, -25]$, $a\in[-1, 1]$ and $b\in[-3, 3]$. Unlike the prior of Section~\ref{sec:ef_prior}, these ranges include combinations of $\widehat{f}_0$, $a$ and $b$ that are not produced by DM decay into $e^-e^+$. This network is trained in the same way as the full network of Section~\ref{sec:sbi_noise} but it estimates the joint four-dimensional posterior rather than only its one- and two-dimensional marginals.  This example is intended to demonstrate how information is propagated from the observed 21-cm power spectrum to the effective heating history and, ultimately, to the underlying physical DM parameters; \emph{the quantitative constraints presented in previous sections and Section~\ref{sec:results} instead use the full inference framework.}

Starting from a mock model specified by its astrophysical and DM parameters, we generate the corresponding 21-cm power spectrum and add the expected instrumental noise. Panel~(a) shows the noiseless power spectrum and the 68 per cent interval of the mock power spectra reconstructed from posterior samples. The SBI network then infers the parameter posterior as shown in panel~(b). The posterior correlations illustrate that the 21-cm power spectrum does not constrain the astrophysical and exotic contributions independently, but instead constrains combinations of parameters that produce compatible thermal histories.

Rather than interpreting the EF parameters individually, we propagate their joint posterior through the effective model, equation~\eqref{eq:3.1}, to reconstruct the underlying heating history. This is shown in panel~(c), where the posterior distribution of the exotic heating rate is compared with the corresponding astrophysical heating contribution. This intermediate step is central to our approach: the 21-cm data first constrain the thermal history to which they are directly sensitive, while the connection to a particular particle model is made only subsequently.

Finally, as we detail in the next section, panel~(d) maps the reconstructed heating histories onto the physical DM parameter space by comparing them with the deposition histories predicted by a given particle physics model which energy deposition history can be obtained from \textit{DarkHistory}. The dominant posterior mode recovers the injected DM mass and lifetime, which also reflects the degeneracy discussed above: different DM masses can produce very similar heating histories over the redshift range probed by the 21-cm signal, provided the lifetime is adjusted to reproduce the corresponding amplitude. Consequently, even an accurately reconstructed heating history does not necessarily imply a unique mapping back to the underlying particle properties.

Figure~\ref{fig:diagram} therefore summarizes the hierarchy of the inference used throughout this work $\widetilde{\Delta}^2_{21}(k,z)\longrightarrow p(\boldsymbol{\theta}_{\rm EF},\boldsymbol{\theta}_{\rm gal}\mid\mathbf{x}) \longrightarrow p[\epsilon_{\rm exo, heat}(z)\mid\mathbf{x}] \longrightarrow  p(m_{\chi}, \tau_{\chi} \mid \mathbf{x})$. The first two stages are determined by the 21-cm data and the effective description of the resulting heating history, without requiring the inference to follow the detailed particle cascade or commit directly to a specific DM mass, lifetime, or injection spectrum. In this sense, the intermediate heating-history reconstruction is expected to be able to provide a comparatively agnostic interface between the 21-cm observable and the underlying particle physics: the data constrain the thermal impact of any additional energy deposition in the quantities to which the 21-cm signal is directly sensitive. The final mapping to $(m_{\chi},\tau_{\chi})$ is then performed separately and necessarily introduces the assumptions associated with a particular class of particle models and deposition calculations. This separation allows us to distinguish constraints that arise directly from the 21-cm measurement from those that depend on the subsequent particle-physics interpretation, and makes the inferred heating history reusable for alternative exotic scenarios that produce comparable deposition histories.

\section{Constraints on exotic heating and dark matter}
\label{sec:results}

We now use the inference framework developed and validated in the previous sections to quantify what future 21-cm power-spectrum measurements can tell us about exotic heating. In Section~\ref{sec:upper_limits}, we begin with the standard null-signal case, in which the mock observation contains no appreciable DM contribution (see also \citealt{Liu_2018, Facchinetti_2024, Sun2023, Agius2025, sun2025}). In this regime, the 21-cm data can be used to place an upper limit on the allowed exotic heating history and, after mapping through a specified particle model, a corresponding lower limit on the DM lifetime. Our sensitivity forecast are then compared to DM limits from astro-particle physics observations (see \citealt{Cirelli2024} for a review and \citealt{Essig_2013, Boudaud_2017, Cirelli_2023, luque2024importancecosmicraypropagation, De_la_Torre_Luque_2025, Balaji_2025, Leane_2026, koechler2026constrainingdarkmatterusing} in the particular case of DM decays).

The main focus of this work, however, is the complementary regime in which exotic heating is actually present in the data. In Section~\ref{sec:dm_recovery}, we therefore ask whether a non-zero DM contribution can be identified and, more importantly, whether the information encoded in the 21-cm power spectrum is sufficient to recover the underlying particle properties. After establishing the upper-limit sensitivity, we turn to mock observations generated with specific DM masses and lifetimes and examine how well their heating histories, and ultimately $(m_{\rm \chi},\tau_{\chi})$, can be reconstructed. This allows us to distinguish the ability of 21-cm observations to exclude excessive heating from their ability to characterize a detected exotic contribution.

\subsection{Upper limits in the absence of a detectable DM contribution}
\label{sec:upper_limits}

We first consider the conventional null-signal scenario, in which the mock 21-cm observation contains no DM contribution. In this case, the posterior on the exotic heating amplitude is consistent with no exotic heating: it is approximately flat at small amplitudes of $\epsilon^{\rm EF}_{\rm exo,heat}$, where the exotic heating has no detectable effect, and falls off above a certain amplitude. The data therefore constrain how much additional heating could be present without producing a detectable modification to the 21-cm power spectrum. This upper limit on the heating contribution can subsequently be translated into a lower limit on the DM lifetime, since shorter lifetimes correspond to a larger energy-injection rate.

For each mock observation, we use the SBI posterior to reconstruct the allowed distribution of $\epsilon_{\rm exo, heat}^{\rm EF}$ as shown in Fig.~\ref{fig:diagram}, or equivalently $f_{\rm heat}^{\rm EF}(z)/\tau$. We then compare this distribution with the deposition histories, $\epsilon_{\rm exo, heat}^{\rm DH}(z)$, predicted by \textit{DarkHistory} for DM decay into $e^-e^+$ pairs over $10^{6}\leq m_{\chi}/{\rm eV}\leq10^{12}$. For a given $(m_{\chi},\tau_{\chi})$, we quantify the consistency of the predicted heating history with the reconstructed upper limit using a conservative\footnote{The reconstruction of $\epsilon_{\rm exo, heat}(z)$ at different redshifts is correlated because all redshift bins are generated from the same underlying EF parameters. We therefore avoid treating the individual redshift bins as independent constraints. Instead, we adopt a small set of 10 representative redshifts over $5\lesssim z \lesssim 15$ (see Table~\ref{tab:zbins}), chosen to be sufficiently separated to reduce the covariance between neighboring bins and use the mean of their one-sided likelihoods when constructing the lifetime constraint. We have verified that modest changes to the selected redshifts do not change the qualitative conclusions.} one-sided likelihood
\begin{equation}
    \log\mathcal{L}(m_{\chi},\tau_{\chi}) =  \left\langle \log \left[ 1 + \text{erf} \left( \frac{t_{i}}{\sqrt{2} \sigma_{i}} \right) \right]\right\rangle_i \,,
    \label{eq:upper_limit}
\end{equation}
where $t_i = \epsilon_{\rm exo, heat}^{\rm EF}(z_i) - \epsilon_{\rm exo,heat}^{\rm DH}(z_i\mid m_{\chi},\tau_{\chi})$ and $\sigma_i$ characterizes the uncertainty in the reconstructed heating contribution at redshift $z_i$. We sample the resulting lifetime posterior and quote the 95 per cent credible lower bound on $\tau_{\chi}$ at each particle mass.

\begin{figure}
	\includegraphics[width=\columnwidth]{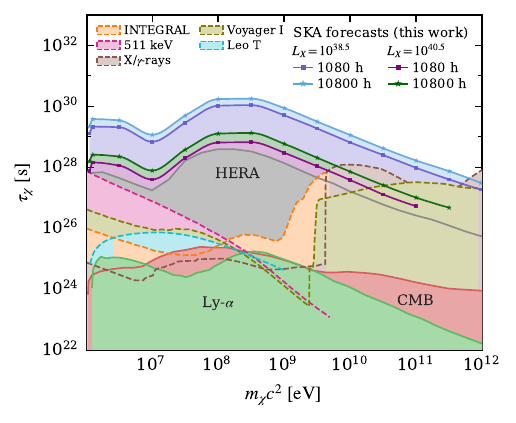}
    \caption{Projected 95\% credible lower limits on the lifetime $\tau_{\chi}$ of DM decaying into $e^-e^+$ pairs as a function of particle mass $m_\chi$, assuming mock observations with no DM contribution. Lines show the limits inferred from the 21-cm power spectrum with our SBI framework for the weak- and strong-galaxy-contribution scenarios, $\log_{10}(L_X)=38.5$ and $40.5$, respectively, and \textit{SKA}-Low integration times of $1080$ and $10800$~h; lifetimes below each curve are excluded. The shaded bands illustrate the variation in the projected constraint associated with the assumed astrophysical heating scenario.
    For comparison, we show existing constraints from the CMB (red) \citep{Slatyer_2017, Capozzi_2023}, Ly$\alpha$ observations (green) \citep{Liu_2021, Capozzi_2023} (solid lines), together with astrophysical bounds (dashed lines): INTEGRAL/IBIS (orange) \citep{koechler2026constrainingdarkmatterusing}, the 511~keV line (magenta) \citep{De_la_Torre_Luque_2025},  X- and $\gamma$-ray observations (brown) \citep{Essig_2013, Massari_2015, Cohen_2017, Balaji_2025}, Voyager~I and AMS-02 cosmic-ray data (olive) \citep{Boudaud_2017, Boudaud_2019, De_la_Torre_Luque_2025}, and the heating of the Leo~T dwarf galaxy (cyan) \citep{Wadekar_2022, Leane_2026}; above a few GeV, the X/$\gamma$-rays and cosmic ray bounds are continued with the Fermi-LAT limits \citep{Massari_2015}. For each astrophysical probe we show the benchmark result of the corresponding analysis. We also show the HERA forecast of \citet{Facchinetti_2024} (grey). Both the observing time and the assumed level of astrophysical heating have a substantial effect on projected \textit{SKA}-Low sensitivity. At the highest masses, the SGC limits flatten because the data no longer constrain the exotic heating there, so the limits are instead set by the lower edge of the prior, $\tau_\chi = 10^{26}$\,s.} 
    \label{fig:exclusion}
\end{figure}

Figure~\ref{fig:exclusion} shows the resulting upper limits on the lifetime of DM decaying into $e^-e^+$ pairs. We consider the WGC and SGC scenarios introduced in Table~\ref{tab:mock_models}, corresponding to $L_X =10^{38.5}$ and $10^{40.5}\ {\rm erg}\ {\rm s}^{-1}\ {\rm M}_\odot^{-1}\ {\rm yr}$, respectively, and \textit{SKA}-Low integration times of $1080$ and $10800$~h. The mass dependence of the constraint is non-monotonic, reflecting the mass dependence of the energy-deposition history. For both astrophysical scenarios, the strongest constraints occur around $m_\chi\sim10^{8}$--$10^{9}\,{\rm eV}$ and weaken towards both lower and higher particle masses.

The assumed astrophysical heating has a clear impact on the inferred lifetime limits. For a fixed integration time, the WGC scenario consistently yields stronger constraints than the SGC case, since a weaker conventional X-ray background leave the 21-cm signal more sensitive to an additional exotic heating contribution. Around the most strongly constrained masses, the WGC limits reach $\simeq10^{30}$~s for the $1080$~h observation, whereas the corresponding SGC constraints are lower by a factors of $\sim15$. This difference reflects the increasing degeneracy between exotic and galaxy-driven heating as $L_X$ increases. 

The observing time also contributes significantly to the projected sensitivity. Increasing the integration from $1080$ to $10800$~h would strengthen the lifetime limits by several factors over much of the particle-mass range for both astrophysical scenarios. This indicates that instrumental sensitivity remains important in the regime explored here. The final sensitivity is therefore set by the combination of thermal noise and uncertainty in the conventional heating contribution: longer observations improve the ability to exclude weaker exotic heating, while a stronger galactic X-ray background reduces the contrast of the same DM contribution.

\begin{figure*}
 	\includegraphics[width=\textwidth]{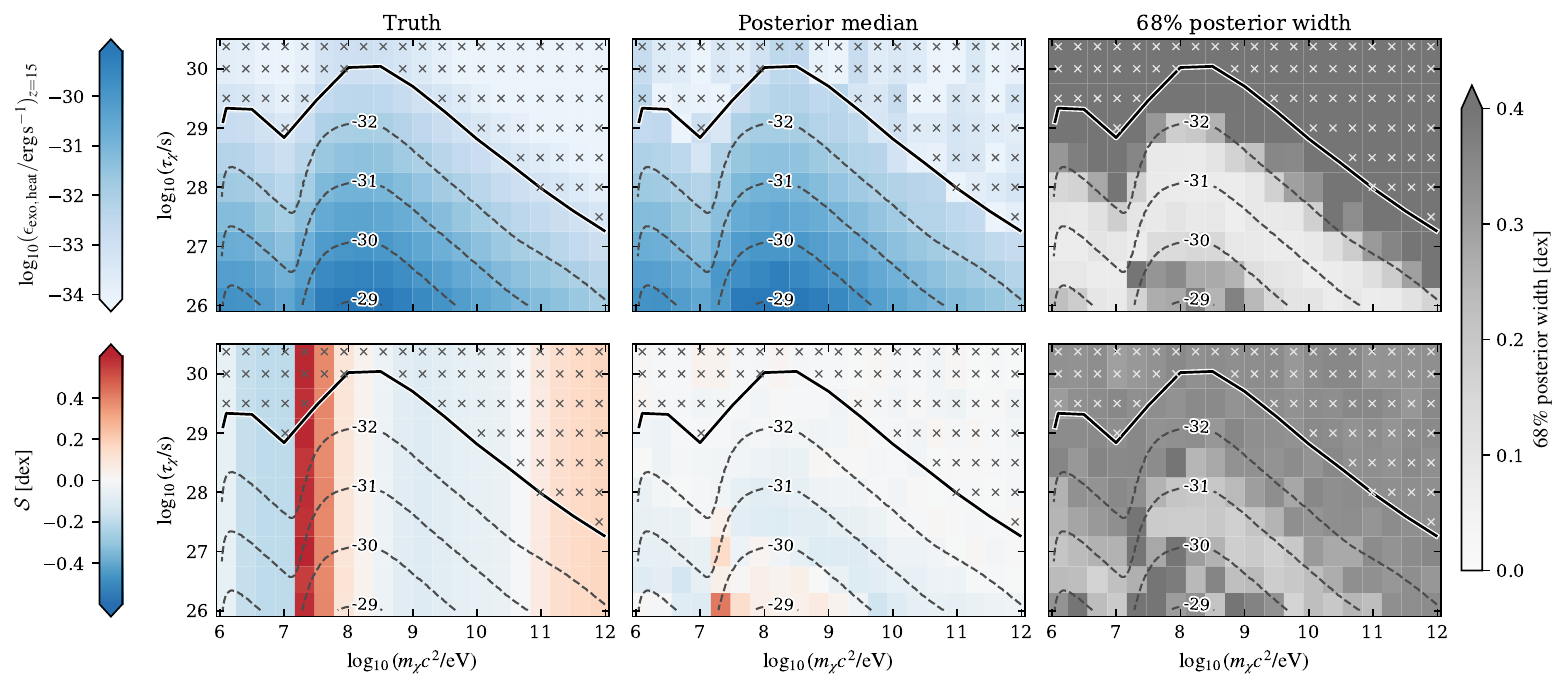} 
    \caption{Recovery of the amplitude and redshift evolution of the exotic heating history across the grid of injected DM decay models, for an \textit{SKA}-Low integration time of $1080$~h. The horizontal and vertical axes show the injected particle mass and lifetime, respectively. The top row shows the heating amplitude, $\log_{10}(\epsilon_{\rm exo, heat}/ \rm erg ~s^{-1})_{z=15}$, while the bottom row shows the shape statistic, $\mathcal{S}$, expressed in the logarithmic scale of $d$ dex corresponding to a factor $10^d$. From the left to right, the columns show the truths computed directly from \textit{DarkHistory}, the posterior median recovered by the SBI framework, and the corresponding 68\% posterior width. The labeled curves illustrate the iso-amplitude direction for $\log_{10}(\epsilon_{\rm exo,heat}/ \rm erg ~s^{-1})=-32$, -31, -30, and -29 while the top solid curve shows the \textit{SKA}-Low non-detection boundary obtained in Fig. \ref{fig:exclusion}. We consider models above this line non-detection and mark them with crosses. The heating amplitude is accurately reconstructed throughout most of the detectable region, whereas the redshift evolution is recovered much less faithfully and only over a more restricted range of signal strengths.} 
    \label{fig:heating_recovery_map}
\end{figure*}

For comparison, Figure~\ref{fig:exclusion} also shows existing constraints (see the caption for references) on DM decay into $e^-e^+$ from cosmological probes (CMB and Ly$\alpha$ forest observations) and from astrophysical probes (X- and $\gamma$-rays observations, including INTEGRAL and the 511~keV line, Voyager~I cosmic-ray measurements, and the heating of Leo~T, together with the 21-cm Fisher-matrix forecast for HERA of \citet{Facchinetti_2024}. Since the latter assumes a different instrument, astrophysical model and statistical method, this comparison should be regarded as indicative\footnote{\citet{Facchinetti_2024} consider 1000\,h of HERA observations, a fiducial astrophysical model with $\log_{10} L_{\rm X} = 40$ and different values of the remaining galaxy parameters (see their Table~1), and derive their bounds from a Fisher-matrix analysis. The differences in instrument sensitivity and in the assumed level of astrophysical X-ray heating are likely to account for most of the difference between the two sets of limits.}. Despite deriving the particle constraints only after first reconstructing the effective heating history, we recover the same qualitative conclusion as previous analyses that the 21-cm signal can place complementary lower limits on the lifetime of decaying DM, with the sensitivity depending strongly on particle mass through the corresponding deposition history. The agreement with previous 21cm analysis is an important consistency check of the effective-model approach: the intermediate reconstruction of $\epsilon_{\rm exo,heat}(z)$ retains the information required to recover the familiar particle-physics exclusion behavior, while keeping the initial 21-cm inference comparatively agnostic to the detailed underlying particle model. Our projected limits can, moreover, compete with the most recent bounds from astro-particle physics analysis, $m_\chi c^2\lesssim5$\,GeV in the SGC scenario, and up to $m_\chi c^2\sim 100$\,GeV in the WGC scenario, above which X- and $\gamma$-ray observations and Voyager~I measurements provide stronger constraints in the case of DM decays to electron positron pairs. Note that these astroparticle physics  limits can also be subject to significant modeling uncertainties. For instance, the X-ray limits in the low mass range (dashed brown limits) depend on how the electrons and positrons produced by DM propagate through the Galaxy. Varying the Alfv\'en velocity, which controls their reacceleration, can shift these limits by up to three orders of magnitude \citep{De_la_Torre_Luque_2025, koechler2026constrainingdarkmatterusing}.

These null-signal constraints therefore serve both as an illustrate example against the conventional sensitivity forecast of 21-cm observations and as a validation of our effective-model strategy. The more distinctive advantage of this framework emerges when an exotic contribution is present: rather than only asking which particle models can be excluded, we can first reconstruct the heating history implied by the data and then ask whether its amplitude and redshift evolution contain sufficient information to recover the underlying DM mass and lifetime without the need of extra training of the network.

\subsection{Recovering a non-zero dark-matter contribution}
\label{sec:dm_recovery}

The upper limits derived in Section~\ref{sec:upper_limits} address the usual question of how strongly 21-cm observations can constrain DM models when no exotic contribution is detected. We now turn to the new question that we address  in this work: if DM decay contributes appreciably to the thermal history of the IGM, can the 21-cm power spectrum be used not only to identify the additional heating, but also to infer the physical properties of the underlying DM? We consider a grid of mock observations with different injected particle masses and lifetimes and pass each model through the complete pipeline. The same grid is analyzed for \textit{SKA}-Low integration times of $1080$ and $10800$~h. For this experiment, the astrophysical parameters are fixed to the WGC values in Table~\ref{tab:mock_models}, allowing us to isolate how the recovery depends on the strength and redshift evolution of the exotic contribution.

It is worth noting that a useful feature of the effective-model approach is that it allows us to separate two questions that would otherwise be conflated in a direct inference of $(m_\chi,\tau_\chi)$. First, how much information does the 21-cm signal contain about the exotic heating history from leptonic decays itself? Second, given that heating history, how uniquely can it be associated with a particular particle mass and lifetime? As we show below, these two questions have rather different answers.

\subsubsection{Recovery of the heating amplitude and shape}

We first characterize the information recovered directly at the level of the heating history. The overall amplitude is described by $\widehat{f}_0$, while the detailed redshift dependence is encoded by the remaining EF parameters. As discussed in Section~\ref{sec:mock_validation}, the individual shape parameters $a$ and $b$ are strongly correlated and are therefore not particularly useful diagnostics of whether the physical heating history has been reconstructed. To first order, the shape of the heating history over the redshift interval most relevant to the 21-cm power-spectrum constraints can be described by the change in $\epsilon_{\rm exo,heat}(z)$ across that range. We therefore define
\begin{equation}
\mathcal{S} \equiv \log_{10}\epsilon_{\rm exo,\,heat}(z_0) - \log_{10}\epsilon_{\rm exo,\,heat}(z_{\rm min})\,,
\label{eq:S}
\end{equation}
where $z_0=15$ is the pivot redshift of the EF and $z_{\rm min}=5$ is the lowest redshift included in our analysis\footnote{We have verified that defining $\mathcal{S}$ between e.g. $z=8$ and 10 yields qualitatively similar results.}. Over this range, the variation among the DM heating histories  considered here is dominated by an overall tilt, i.e.\ a monotonic increase or decrease of the heating rate with redshift, rather than by more complex features. Consequently,  we expect that $\mathcal{S}$ provides a compact measure of the mass-dependent shape that is independent of the overall normalization.
\begin{figure*}
 	\includegraphics[width=\textwidth]{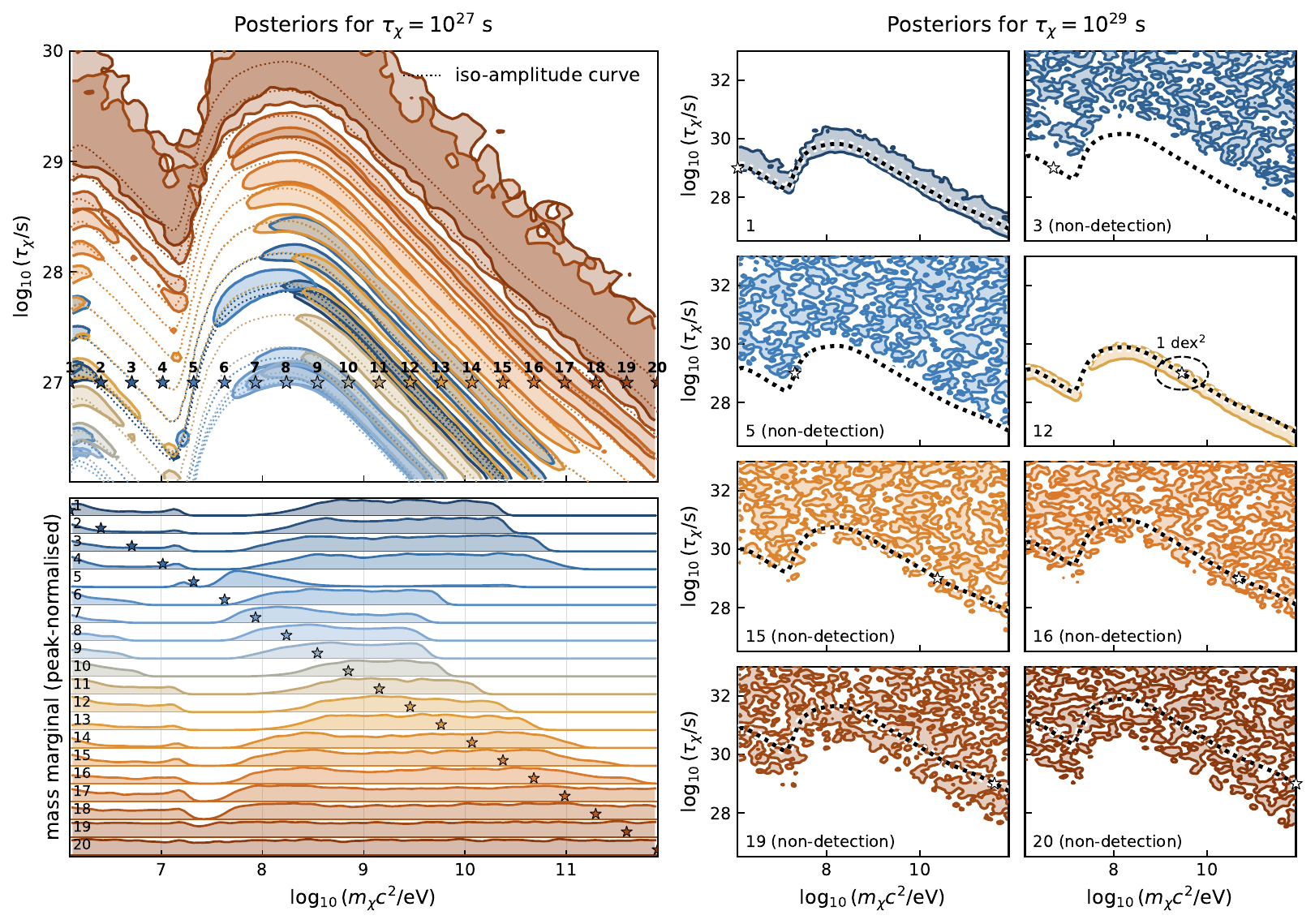}
    \caption{Mapping the recovered heating history onto the DM mass--lifetime parameter space. \textit{Left:} recovered $(m_\chi, \tau_\chi)$ 68\% posterior for mocks with a fixed short injected lifetime of $10^{27}$~s and varying particle mass. Stars mark the injected model, while the lower subpanel shows the marginalized mass posteriors. For these detectable models, the posterior follows a narrow energy deposition iso-amplitude band, reflecting the accurate recovery of the heating normalization, but can remain broad or multi-modal along this direction. \textit{Right:} posterior for mocks with a longer lifetime of $10^{29}$~s. Detectable models in general show wider posterior distributions than their counterparts on the left, whereas non-detections produce substantially broader posteriors extending towards long lifetimes.}  
    \label{fig:fixed_tau_recovery}
\end{figure*}
Figure~\ref{fig:heating_recovery_map} compares the recovery of the overall heating amplitude and that of its redshift evolution across the injected $(m_\chi,\tau_\chi)$ grid. The top row shows $\log_{10}(\epsilon_{\rm exo,heat}/ \rm erg~s^{-1})_{z=15}$, while the bottom row characterizes the shape of the heating history with $\mathcal{S}$.  In all panels, the top solid curve shows the \textit{SKA}-Low "non-detection boundary" obtained in Fig. \ref{fig:exclusion}. Models above this line are considered  non-detectable (identified with crosses). 

The difference between the two rows  of Fig.~\ref{fig:heating_recovery_map} is striking. We first consider the amplitude, whose structure in the upper-left panel is closely reproduced by the posterior median in the upper-middle panel. For the detectable models, i.e. those below the non-detection boundary, the recovery is both accurate and precise. In terms of accuracy, the median absolute difference between the recovered and injected values of $\log_{10}(\epsilon_{\rm exo,heat}/ \rm erg~s^{-1})_{z = 15}$ is approximately $0.05$~dex, corresponding to about 12 per cent, with 79 per cent of the mocks recovered to within $0.15$~dex, i.e. within a factor of $\sim1.4$ of the injected value. In terms of precision, the median full width of the 68 per cent credible interval (i.e.\ the difference between the 84th and 16th percentiles) shown in the right panel is approximately $0.17$~dex, corresponding to an uncertainty of about $\pm20$ per cent around the central value. This width decreases to $\sim0.08$~dex ($\pm10$ per cent) for injected amplitudes $-31.5 \lesssim \log_{10}(\epsilon_{\rm exo,\,heat}/{\rm erg\,s^{-1}}) \lesssim -30$, where the amplitude is most strongly constrained. The labeled contours further emphasize that the data are primarily measuring the heating normalization: different combinations of $(m_\chi,\tau_\chi)$ lying along the same contour produce approximately the same $\epsilon_{\rm exo,\, heat}$.  

The recovery progressively weakens towards the non-detection boundary. Above this boundary, the injected DM contribution is too small to produce a measurable modification to the 21-cm power spectrum, and the posterior on $\epsilon_{\rm exo,\,heat}$ correspondingly broadens. Overall, the heating amplitude is therefore recovered with high precision whenever the exotic contribution lies within the sensitivity range of the experiment. This provides a strong constraint on the overall normalization of the additional heating, but does not by itself determine the underlying particle mass and lifetime: models along an iso-amplitude contour of $\epsilon_{\rm exo,\,heat}$ remain approximately degenerate until information from the redshift evolution of the heating history is included.

The recovery of the redshift dependence is considerably weaker. The true $\mathcal{S}$ exhibits a strong mass dependence, including rapidly varying heating histories around $\log_{10}(m_\chi c^2/{\rm eV})\sim7.3$--$7.6$. Much of this structure is absent from the recovered map. Instead, the posterior median remains close to a relatively weakly evolving heating history over a large fraction of the parameter space. An appreciable response to the injected shape is seen only over a restricted range of signal amplitudes, approximately $-31\lesssim\log_{10}(\epsilon_{\rm exo, \, heat}/\rm erg~s^{-1})\lesssim-30$, and even there the variation in $\mathcal{S}$ is substantially weaker relative to the truth.

The uncertainties shown in the right-hand panels reinforce this distinction. The amplitude is tightly constrained over most of the detectable region and broadens rapidly only towards the non-detection boundary, with some additional broadening for the strongest heating models\footnote{We attribute the broadening in the strongest heating regime to the numerical accuracy of our SBI network. Our training set is restricted to $\tau_\chi\gtrsim10^{26}\,{\rm s}$, motivated by existing limits \citep{Slatyer_2017,Capozzi_2023}, so these models lie close to the edge of the training prior. Extending the training set to shorter lifetimes, even if such models are already excluded by other probes, would improve the numerical accuracy in this regime.}. By comparison, the posterior on $\mathcal{S}$ (lower-right panel) remains substantially broader and contains much less information about the injected mass-dependent structure.

The 21-cm power spectrum therefore measures the overall amount of exotic heating much more robustly than its detailed redshift evolution. This distinction is central to the subsequent particle interpretation: a precise measurement of $\epsilon_{\rm exo, \,heat}$ confines the allowed DM models to a narrow iso-amplitude relation in the $(m_\chi,\tau_\chi)$ plane, but determining where the solution lies along this relation requires the information encoded in the shape of $\epsilon_{\rm exo, \,heat}(z)$ to which even SKA may not have sufficient sensitivity.

\subsubsection{Mapping the heating history to particle parameters}

\begin{figure*}
    \centering
    \begin{minipage}[t]{0.49\textwidth}
        \includegraphics[width=\linewidth]{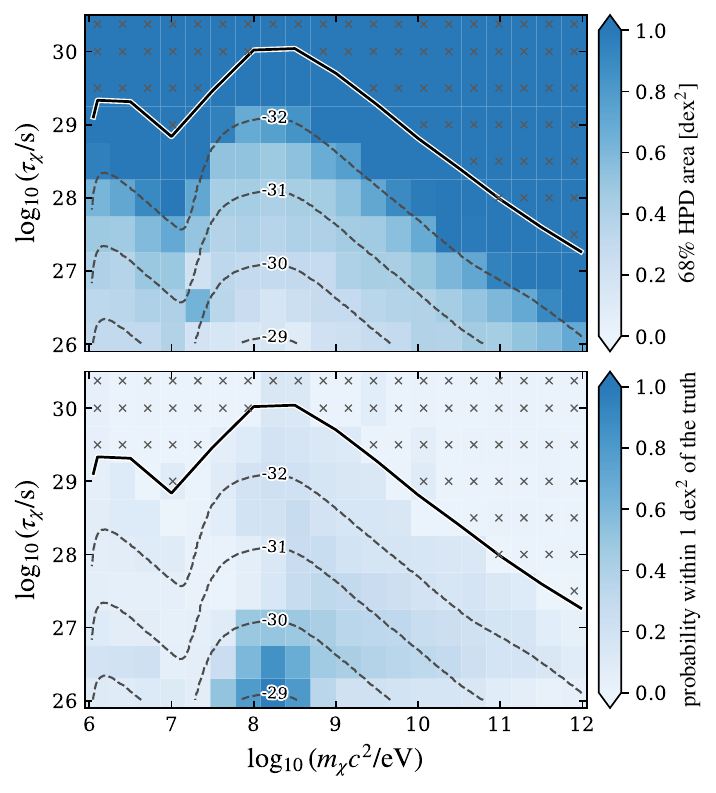}
        \caption{Summary of the recovered $(m_\chi,\tau_\chi)$ constraints across the injected DM model grid for an {\it SKA}-Low integration time of $1080$~h.
        Top: area enclosed by the 68 per cent two-dimensional highest posterior region, providing a measure of the particle inference precision.
        Bottom: posterior probability contained within a $1\,{\rm dex}^2$ circle of the injected $(m_\chi,\tau_\chi)$, providing a complementary measure of how strongly the posterior is concentrated around the correct solution.}
        \label{fig:mtau_recovery_summary}
    \end{minipage}
    \hfill
    \begin{minipage}[t]{0.49\textwidth}
        \includegraphics[width=\linewidth]{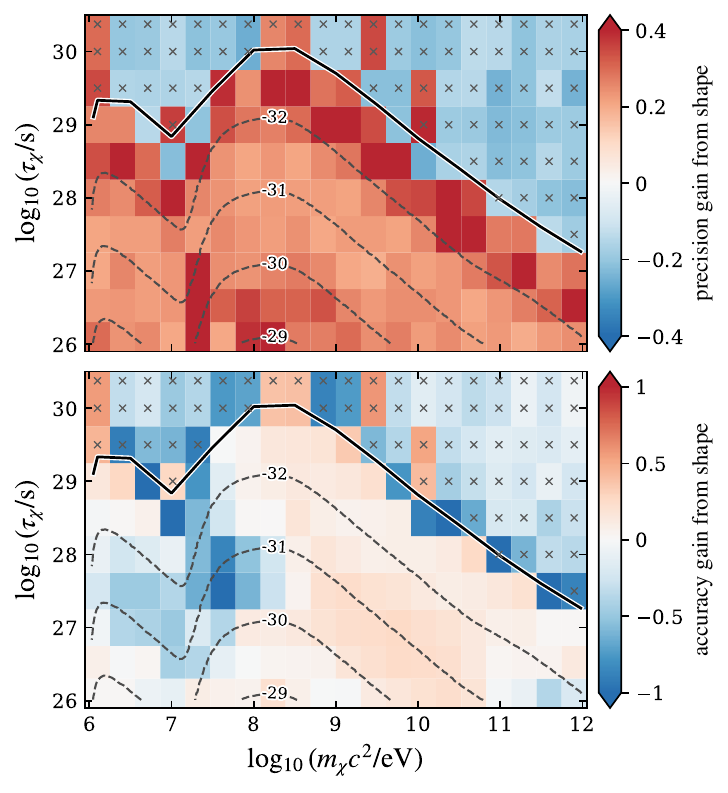}
        \caption{Contribution of the recovered heating-history shape to the inference of $(m_\chi,\tau_\chi)$ for an {\it SKA}-Low integration time of $1080$~h.
        Top: \emph{precision gain}, i.e.\ logarithmic ratio between the 68 per cent HPD area of the amplitude-only posterior to that of the full particle-space posterior.
        Bottom: \emph{accuracy gain}, i.e.\ logarithmic ratio of the posterior probability contained within $1\,{\rm dex}^2$ of the injected $(m_\chi,\tau_\chi)$ between the full and amplitude-only inferences. In both panels, positive values indicate that including the shape information improves the precision and accuracy, producing a more compact posterior than the amplitude constraint alone and increasing the probability around the correct particle model, respectively.}
        \label{fig:shape_information}
    \end{minipage}
\end{figure*}

This behaviour can be understood directly from the structure of the \textit{DarkHistory} predictions. For the decay models considered here, the particle mass primarily controls the shape of the deposition efficiency, while the lifetime rescales the overall energy-injection amplitude. A precise amplitude measurement consequently confines the physical posterior to a narrow energy deposition iso-amplitude band in the $(m_\chi,\tau_\chi)$ plane. Determining where the posterior lies along this band requires information about the redshift dependence of the heating history.

Figure~\ref{fig:fixed_tau_recovery} illustrates how the information recovered for the heating history propagates into the physical $(m_\chi, \tau_\chi)$ posteriors. The left panel fixes the injected lifetime at $10^{27}$~s and varies the particle mass across the grid. For these detectable models, the posterior generally reduces to a narrow curved band that follows the corresponding energy deposition iso-amplitude relation. This reflects the accurate recovery of the normalization $\epsilon_{\rm exo,\,heat}$ in Fig.~\ref{fig:heating_recovery_map} and shows that the combination of $(m_\chi,\tau_\chi)$ that predict a substantially different heating normalization in our prior range of $\log_{10}(m_\chi c^2/{\rm eV})\in(6,12)$ and $\log_{10}(\tau_\chi / {\rm s}) \in (26,33)$ are strongly disfavoured for DM decays into electron positron pairs. The marginalized mass posteriors shown below nevertheless remain broad or multi-modal as several masses produce heating histories that are difficult to distinguish over the redshift interval probed by the inference.

The right panel shows a couple of representative examples spanning the transition from a detectable exotic contribution to an effective non-detection with a longer lifetime of $10^{29}$~s. As the injected lifetime increases, the DM heating becomes smaller and eventually could leave no measurable imprint on the 21-cm power spectrum. We see that, for the detectable cases, the posterior remains concentrated around the iso-amplitude band with slightly wider distribution compared to the $10^{27}$~s case. However, for masses where the heating becomes less significant, the posterior opens towards longer lifetimes and the injected model is no longer recovered as a localized solution. 

These non-detection cases are conceptually different from the benchmark considered in Section~\ref{sec:upper_limits}. There, the mock observation was generated with no DM energy injection at all, and the resulting constraint quantified how large an exotic contribution could be added while remaining consistent with the (mock) data. Here, by contrast, the mock contains a finite DM contribution, but that contribution is too weak to be identified by the observation in the presence of WGC. The inference therefore loses sensitivity to the exact injected lifetime and instead returns primarily a lower bound on $\tau_\chi$, i.e., shorter lifetimes, which would produce stronger heating than allowed by the data, are disfavroured while increasingly long lifetimes remain compatible with the effective non-detection.

Figure~\ref{fig:mtau_recovery_summary} summarizes the recovery of the physical DM parameters across the full injected grid. We characterize the result in two complementary ways. The upper panel shows the area enclosed by the 68 per cent two-dimensional highest posterior distribution (HPD) region, $\mathcal{A}_{68}^{\rm full}$, and therefore measures the precision of the inferred $(m_\chi,\tau_\chi)$ constraint. The posterior generally becomes more compact as the exotic contribution increases, following approximately the posterior width of $\log_{10}(\epsilon_{\rm exo,\,heat}/ \rm erg~s^{-1})$ shown in the upper right panel of Fig. \ref{fig:heating_recovery_map}. This is also consistent with the behaviour seen in the individual posteriors above: once the heating amplitude is measured, combinations of mass and lifetime that predict a different normalization are strongly disfavoured, confining the posterior to a relatively narrow region of the particle parameter space.

Precision alone, however, does not establish that the injected particle parameters have been identified. We therefore show in the lower panel the posterior probability contained within a circle of $1\,{\rm dex}^2$ around the injected $(m_\chi,\tau_\chi)$. As an illustration, the right panel of Fig.~\ref{fig:fixed_tau_recovery} shows this region for mock~12, with $m_{\chi}c^2 = 3\times10^{9} \rm \, eV$ and $\tau_{\chi} = 10^{29} \rm \, s  $. This quantity measures whether the recovered probability is actually concentrated near the correct solution rather than merely forming a compact posterior elsewhere along the allowed mass--lifetime degeneracy. The contrast between the two panels is therefore important: regions with relatively small HPD areas do not always correspond to comparably large probability near the injected model.

This behaviour reflects the hierarchy already evident from the heating-history recovery. The well-measured amplitude strongly restricts the direction perpendicular to an energy deposition iso-amplitude curve, whereas localization along that curve depends on the considerably weaker information carried by the redshift evolution of $\epsilon_{\rm exo,\,heat}(z)$. Consequently, the full $(m_\chi,\tau_\chi)$ posterior can be quite precise even when the particle mass itself remains ambiguous or the dominant mode is displaced from the injected value. In the following subsection, we quantify explicitly how much of the remaining constraint in particle space is contributed by the recovered heating-history shape.

\subsubsection{How much information does heating-history shape contribute}
\label{sec:shape_information}

To quantify how much the redshift evolution of the heating history contributes to the recovery of $(m_\chi,\tau_\chi)$, we construct an amplitude-only reference against which the full particle-space posterior can be compared\footnote{In principle, this could be tested by retraining the inference with an effective model containing only a single amplitude parameter. Here we instead construct the reference directly from the recovered $\widehat{f}_0$ posterior; since $\widehat{f}_0$ shows little posterior correlation with $(a,b)$, this provides a useful approximation without requiring a separate SBI analysis.}. For each mock, we retain the marginalized posterior on $\widehat{f}_0$ but discard all information associated with the redshift evolution of $f_{\rm heat}/\tau_\chi$. For any fixed value of $\widehat{f}_0$ (and equivalently, $\epsilon_{\rm exo,\,heat}$), the \textit{DarkHistory} predictions define an iso-amplitude relation in the $(m_\chi,\tau_\chi)$ plane. We therefore distribute the probability along this relation, with the finite thickness of the band determined by the recovered uncertainty in $\widehat{f}_0$, and truncate the resulting distribution at the boundaries of the adopted particle-parameter prior. The resulting reference thus represents the constraint implied by the measured heating normalization alone.

We define the 68 per cent HPD area of this distribution as the \emph{amplitude-only area},  $\mathcal{A}_{68}^{\rm amp}$. The upper panel of Fig.~\ref{fig:shape_information} compares this with the corresponding area obtained from the full inference, through the \emph{precision gain} $\equiv\log_{10}(\mathcal{A}_{68}^{\rm amp}/\mathcal{A}_{68}^{\rm full})$. Over most of the detectable parameter space, the ratio is above unity: including the recovered redshift evolution makes the particle posterior more compact than would be expected from the amplitude constraint alone. Typically, the full 68 per cent HPD area is reduced to approximately 60 per cent of the amplitude-only value. 

Similarly, a reduction in posterior area does not necessarily imply improved identification of the injected particle model. To test this, the lower panel of Fig.~\ref{fig:shape_information} compares the posterior probability contained within $1\,{\rm dex}^2$ of the injected $(m_\chi,\tau_\chi)$ with the corresponding probability in the amplitude-only reference, through the \emph{accuracy gain} $\equiv\log_{10}(\mathcal{P}^{\rm full}_{1 \rm \, dex^2}/\mathcal{P}^{\rm amp}_{1 \rm \, dex^2})$. In contrast to the substantial reduction in area, the gain in probability around the truth is generally modest. Across much of the grid, the full inference places approximately the same probability near the injected parameters as the amplitude-only case.

The distinction is particularly clear around $\log_{10}(m_\chi c^{2}/{\rm eV})\sim7.3$--$7.6$. These models have some of the most distinctive \textit{DarkHistory} redshift evolution, but, as shown in Fig.~\ref{fig:heating_recovery_map}, this shape is not accurately recovered by the SBI inference. Consequently, including the inferred shape can actually move probability away from the injected particle model relative to the amplitude-only reference. Conversely, a modest apparent gain is seen around $\log_{10}(m_\chi/{\rm eV})\sim9$--$10$, where the \textit{DarkHistory} histories are comparatively weakly evolving and resemble the characteristic shape preferred by the EF posterior. Near the non-detection boundary, however, this comparison becomes unreliable. Between the $\log_{10}(\epsilon_{\rm exo,\,heat}/{\rm erg\,s^{-1}})=-32$ contour and the boundary, the exotic heating is close to the noise level: the 68 per cent width of the amplitude posterior increases from $\sim0.1$ to $\sim0.5$~dex, both the full and the amplitude-only posteriors extend over large regions of the $(m_\chi,\tau_\chi)$ plane, and the probability contained near the injected model is small in both cases. Both ratios in Fig.~\ref{fig:shape_information} are therefore noisy in this region and should not be interpreted as a gain or loss of information.

The comparison demonstrates that the heating-history shape does influence the mapped $(m_\chi,\tau_\chi)$ posterior, but its main effect is often to select particular locations along the iso-amplitude degeneracy rather than to robustly identify the injected particle model. The dominant and most reliable information remains the accurately recovered heating amplitude, which confines the solution to a narrow family of mass--lifetime combinations. The redshift evolution can provide additional discriminatory power where it is both sufficiently distinctive and accurately reconstructed, but over much of the parameter space this information remains weak.

\section{Conclusions}
\label{sec:conclusions}

The redshifted 21-cm signal responds to any process capable of modifying the thermal state of the IGM, and is therefore sensitive to exotic energy injection from a wide range of beyond-standard model scenarios \citep{Slatyer2016,Muoz2018,Sun2023,Facchinetti_2024,AgiusSlatyer2025,sun2025, Agius2025}. Exploiting this connection has conventionally required specifying a particle-physics model in advance and computing its effects on the 21-cm observables, an approach that can be both computationally expensive and is limited to the scenario simulated. In this work, we developed a complementary approach that separates the inference of the exotic-heating history from its subsequent particle-physics interpretation. We focused on energy deposition into heat (see equation~\ref{eq:2}), which provides the dominant contribution to the modification of the 21-cm observables in the scenarios considered here.

To this end, we introduced a three-parameter, Schechter-like description of the heating deposition efficiency $f_{\rm heat}(z)$, comprising an amplitude and two parameters governing its redshift evolution (equation~\ref{eq:3.1}). For DM decay into $e^-e^+$ pairs with $10^{6}\leq m_{\chi}c^{2}/{\rm eV}\leq10^{12}$ and $10^{26}\leq \tau_{\chi}/{\rm s}\leq10^{33}$, this effective parameterization reproduces the \textit{DarkHistory} deposition histories shown in Fig.~\ref{fig:f_gs_ps}, with close agreement also obtained after propagation to the 21-cm observables using \textit{exo21cmFAST}. Figures~\ref{fig:photon_decay} and \ref{fig:elec_anni} further illustrate its potential applicability to other final states and DM annihilation, as discussed in Appendix~\ref{appendix:A}.

We then combined this effective description with simulation-based inference to assess the information accessible through mock {\it SKA-Low} observations of the 21-cm power spectrum, for integration times of 1080 and 10800~h. The inference uses a physically informed prior constructed from \textit{DarkHistory} calculations, and accounts for the astrophysical contribution of ACGs through the posterior distribution obtained by \cite{Qin_2025} (Table~\ref{tab:mock_models} and Fig.~\ref{fig:DH_prior}). Starting from the mock power spectrum, we infer the effective heating parameters jointly with the astrophysical parameters, reconstruct the allowed exotic heating histories, and finally translate them into constraints on $(m_\chi,\tau_\chi)$ for the adopted decay final state (Fig.~\ref{fig:diagram}). This intermediate reconstruction makes explicit how the uncertainties in the amplitude and redshift evolution of the heating propagate into the particle-physics interpretation. 

Our main result is that the overall amplitude of the exotic heating is recovered considerably more robustly than its redshift evolution, even in the case where the astrophysical heating contribution is strong; see Fig.~\ref{fig:fheat_amplitude}. For detectable DM contributions, the typical 68\% uncertainty on the heating amplitude is ${\sim}0.17$~dex (20\%) across the explored mass range, for lifetimes shorter than $10^{29}$s, where the DM heating contribution is sufficient to affect the 21-cm signal. By contrast, the shape of the heating history is constrained only within a restricted range of signal strengths, approximately $-31\lesssim\log_{10}(\epsilon_{\rm exo, \,heat}/\rm erg~s^{-1})\lesssim-30$ (Figs.~\ref{fig:fheat_shape} and \ref{fig:heating_recovery_map}). This pattern persists for the more sensitive 10800~h configuration: the additional sensitivity yields only limited improvement in the shape reconstruction, mainly for the poorly reconstructed masses $m_\chi \sim10^{7.3}$ and $10^{7.6} {\rm eV}/c^2$. Increasing the observing time therefore does not, in general, allow the redshift evolution of the exotic heating to be tightly constrained, despite the precise recovery of its amplitude. 

The difference between amplitude and shape recovery directly affects the particle-physics interpretation of our results. A well-recovered exotic heating amplitude confines the mapped $(m_\chi,\tau_\chi)$ posterior to a narrow iso-amplitude relation, restricting the combinations of mass and lifetime capable of producing the inferred heating contribution. This already provides a meaningful constraint on the particle parameter space, even though the posterior can remain extended along that relation or, in some cases, multi-modal, since distinct combinations of mass and lifetime can produce similar heating histories as shown in Fig.~\ref{fig:fixed_tau_recovery}. Breaking these degeneracies requires information on the redshift evolution of the heating: although the shape is only weakly recovered across much of the explored parameter space, Figures~\ref{fig:mtau_recovery_summary} and \ref{fig:shape_information} show that it does help identify the injected $(m_\chi,\tau_\chi)$. Inferring the underlying particle properties therefore requires sensitivity to both amplitude and the redshift-dependence of the exotic heating, while the amplitude alone already quantifies the exotic thermal contribution to the 21-cm signal and substantially restricts its possible particle-physics interpretations. 

The same framework can also be used to derive exclusion limits when no exotic heating is detected, in which case upper bounds on the heating amplitude translate into lower limits on the DM lifetime (Fig.~\ref{fig:exclusion}). For 1080~h of observation, the projected limits reach ${\sim}10^{30}$~s for  $m_\chi\sim10^8$--$10^9 {\rm eV}/c^2$ in the weak galaxy heating scenario, strengthening to several $10^{30}$~s for 10800~h. These limits exceed the existing constraints from CMB and Ly$\alpha$ forest observations \citep{Slatyer_2017,Liu_2021,Capozzi_2023}, and previous 21-cm forecasts for HERA \citep{Sun2023,Facchinetti_2024} over the same mass range, indicating that {\it SKA}-Low could significantly extend the accessible range of DM lifetime in both astrophysical scenarios and be competitive with current astrophysical limits. 

Our results demonstrate that future 21-cm measurements can constrain the thermal impact of exotic energy injection even when the underlying particle properties cannot be uniquely determined and establish the value of reconstructing this thermal impact as an intermediate step between 21-cm observations and particle-physics constraints. These results rely on several simplifications, including a spatially homogeneous exotic heating, the neglect of backreaction, and a prior constructed for DM decay into $e^-e^+$, which future work should relax. In particular, extending and validating the EF for additional energy-injection scenarios would allow alternative physical mechanisms to be tested against the inferred heating history, and would expand the range of non-standard processes that can be constrained through their effects on the 21-cm signal. Future work will also focus on improving the reconstruction of the redshift evolution of the exotic heating, with the aim of breaking the remaining degeneracies between the underlying particle parameters. 

\section*{Acknowledgements}
The authors gratefully acknowledge the HPC support from OzSTAR and Gadi in Australia. YQ and DMD are supported by the ARC Discovery Early Career Researcher Award (DECRA) through fellowship \#DE240101129. LLH has been supported by the Fonds de la Recherche Scientifique F.R.S.- FNRS as a senior research associate and is member of BLU-ULB (Brussels Laboratory of the Universe, blu.ulb.be). She acknowledges the support of the FNRS research grant number J.0134.24, the ARC program of the Federation Wallonie-Bruxelles and the support of the IISN convention No. 4.4503.15.
OpenAI's ChatGPT was used to assist with language revision and Anthropic's Claude was used for the development and verification of the analysis workflow. All scientific decisions, validation of the results, and responsibility for the final manuscript remain with the authors.

\section*{DATA AVAILABILITY}

The data underlying this article will be shared on reasonable request
to the corresponding author.



\bibliographystyle{mnras}
\bibliography{references_final.bib} 



\appendix 

\section{Generality of the effective description}
\label{appendix:A}
    
\begin{figure*}
    \includegraphics[width=\textwidth]{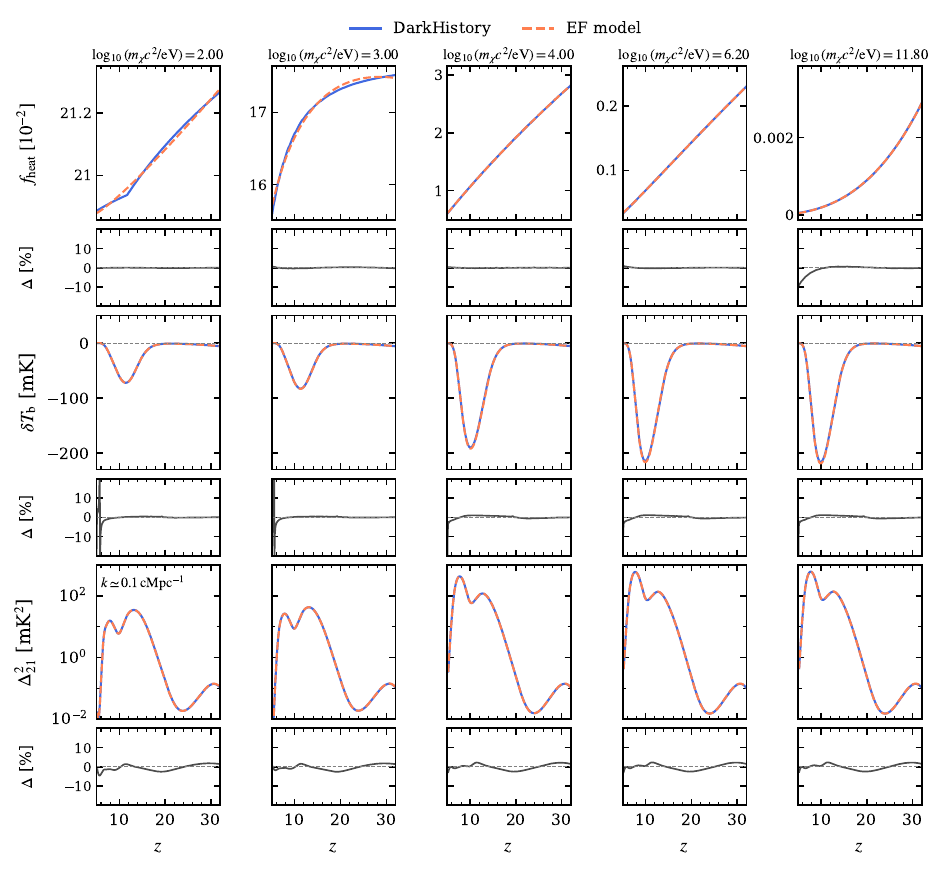}
\caption{Comparison of the effective model (EF) with \textit{DarkHistory} for DM decay into $\gamma\gamma$ pairs with $L_{\rm x} = 10^{38.5}$ galaxy contribution. Columns show five representative particle masses, with the lifetime fixed at $\tau_{\chi}=10^{28}\,{\rm s}$. The main panels show the heating efficiency $f_{\rm heat}$ (top), the global 21-cm signal (middle), and the 21-cm power spectrum at $k=0.1 {\rm cMpc}^{-1}$ (bottom). Each lower subpanel shows the corresponding percentage fractional difference between the EF and DH predictions. Fractional residuals in the global signal become large near $\delta T_{b}$ zero crossings even when the absolute differences are small.}
    \label{fig:photon_decay}
\end{figure*}

Although the EF model used throughout this work is calibrated primarily for DM decay into $e^-e^+$ pairs, its applicability could be expected not to be restricted to this particular final state. Once energetic electrons, positrons, or photons are injected, their subsequent cooling and energy deposition are determined by their species and energy spectrum rather than by the physical process that produced them. Different particle models therefore lead to different deposition histories, but these histories should still be represented by the same low-dimensional effective form provided that its redshift evolution is sufficiently flexible. Figure~\ref{fig:photon_decay} illustrates this explicitly for DM decaying into $\gamma\gamma$ channel, in analogy with the $e^{-}e^+$ case shown in Fig.~\ref{fig:f_gs_ps}. The EF parameterization  provides a good description of the heating histories obtained from \textit{DarkHistory} for both decay channels. These results motivate extending the framework to  DM decays to other final state  scenarios after validation of the EF description for the corresponding deposition histories and recalibrating the mapping between the particle model and the EF parameters.

One can wonder if the EF could be applied to other forms of exotic energy injection beyond DM decays.  One example would be DM annihilation, in which case the energy injection rate scales much more steeply with redshift than in the case of decays as soon as the late times boost from structure formation is taken into account. In particular, in the latter case, the  injected energy per unit volume and time can be written as
\begin{equation}
\left(\frac{dE}{dVdt}\right)_{\rm inj}^{\rm annihilation}
=
(1+z)^6
\frac{\rho_{\rm \chi,0}^{2}c^2\langle\sigma v\rangle}
{m_{\chi}} \left[ 1 + \mathcal{B}(z)\right]\,,
\label{eq:annihilation}
\end{equation}
where $m_{\chi}$ is the DM particle mass and $\langle\sigma v\rangle$ is the velocity-averaged annihilation cross-section. The boost factor $\mathcal{B}(z)$ quantifies the enhancement of the spatially averaged DM annihilation rate due to clustering, relative to a homogeneous distribution with the same mean density. 

The formation of dense haloes and subhaloes therefore increases the annihilation rate compared with the homogeneous case. This enhancement is small when the DM distribution is nearly uniform and grows as structure develops. Its magnitude and redshift dependence are determined by the abundance and internal structure of haloes and subhaloes, including their density profiles, concentration--mass relation, and minimum mass \citep{Lopez-Honorez2016,Liu2016b, FrancoAbellan:2023sby}. 
\begin{figure*}
    \includegraphics[width=\textwidth]{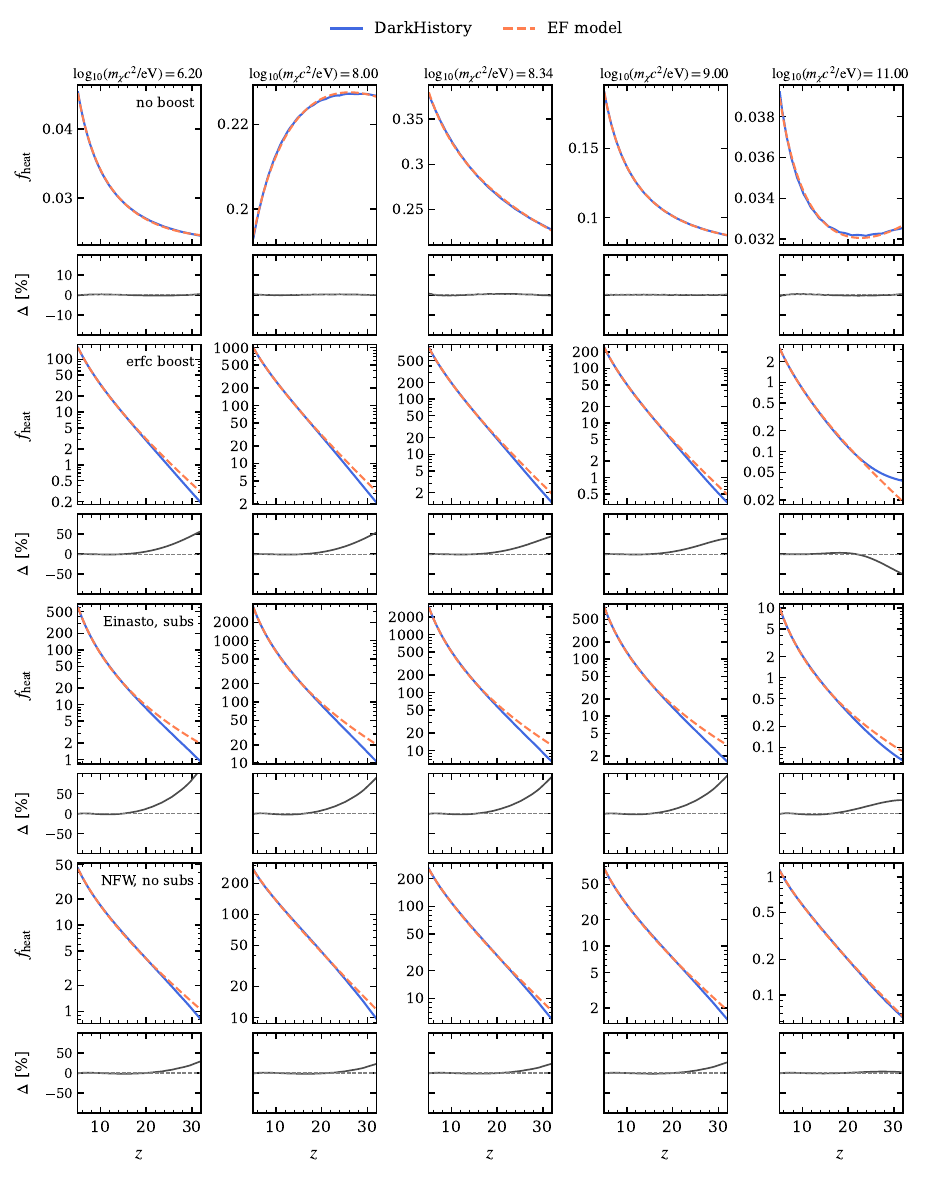}
\caption{Comparison of the effective model (EF) with \textit{DarkHistory} for s-wave DM annihilation into $e^-e^+$ pairs with $L_{\rm x} = 10^{38.5}$. Columns show five representative particle masses, with the velocity-averaged cross-section fixed to $\langle\sigma v\rangle = 10^{-28}\,{\rm cm^{3}\,s^{-1}}$. Rows correspond to different structure-formation boosts: no boost, the erfc parametrization of \citet{Evoli_2014}, and the Einasto profile with substructure and the NFW profile without substructure of \citet{Liu2016b}. Each lower subpanel shows the corresponding percentage fractional difference between the EF and DH predictions.} 
    \label{fig:elec_anni}
\end{figure*}
Let us emphasize that going from injected to deposited energy, the boost factor should properly be integrated out throughout the deposition history and not just simply factored out to multiply the fraction of energy deposited by the smooth DM distribution at a given redshift, see the discussion in e.g.~\citep{ Slatyer_2013, Lopez-Honorez2016}.
In Fig.~\ref{fig:elec_anni}, we show with  blue continuous lines the  energy deposited in to heat normalized to the injection rate of the smooth DM component as a function of the redshift,
 self-consistently evaluated with \textit{DarkHistory}. This is done  for four different boost prescriptions (four rows) assuming s-wave DM annihilation into $e^-e^+$. We still denote the plotted quantity with $f_{\rm heat}$ even though,  in the cases where non zero boost is considered, $f_{\rm heat}$  can exceed unity by far~\citep{Slatyer_2013}.
 
 In the first row of Fig.~\ref{fig:elec_anni}, we neglect the late time boost, i.e. we set $\mathcal{B}(z)=0$, providing a reference case for annihilation in a homogeneous DM distribution. The remaining three rows illustrate how different available boost prescriptions, implemented in \textit{DarkHistory} \citep{Liu2016b, Liu_2019DH},
 can affect the predictions.  We first consider the erfc parameterization of \citet{Evoli_2014}, $\mathcal{B}(z)\propto b_h (1+z)^{-\delta}\,{\rm erfc}[(1+z)/(1+z_{\rm h})]$, with $b_h = 1.6 \times10^{5} , \delta = 1.54 , z_h = 19.5$, corresponding to a minimum halo mass of $10^{-3}\,{\rm M_\odot}$. The other two prescriptions are from \citet{Liu2016b}: an Einasto profile including substructure and an NFW profile without substructure, which yield the largest and smallest boost, respectively, among the halo models considered in that work. The difference between these predictions is driven primarily by the adopted concentration--mass relations for low-mass haloes, rather than by the profile shapes themselves. Within these models, varying the minimum halo mass between $10^{-9}$ and $10^{-3}\,{\rm M_\odot}$ changes the effective DM density by approximately a factor of two, with larger differences at higher redshift \citep{Liu2016b}.
 \begin{figure*}
    \renewcommand{\thefigure}{B1}
    \includegraphics[width=\textwidth]{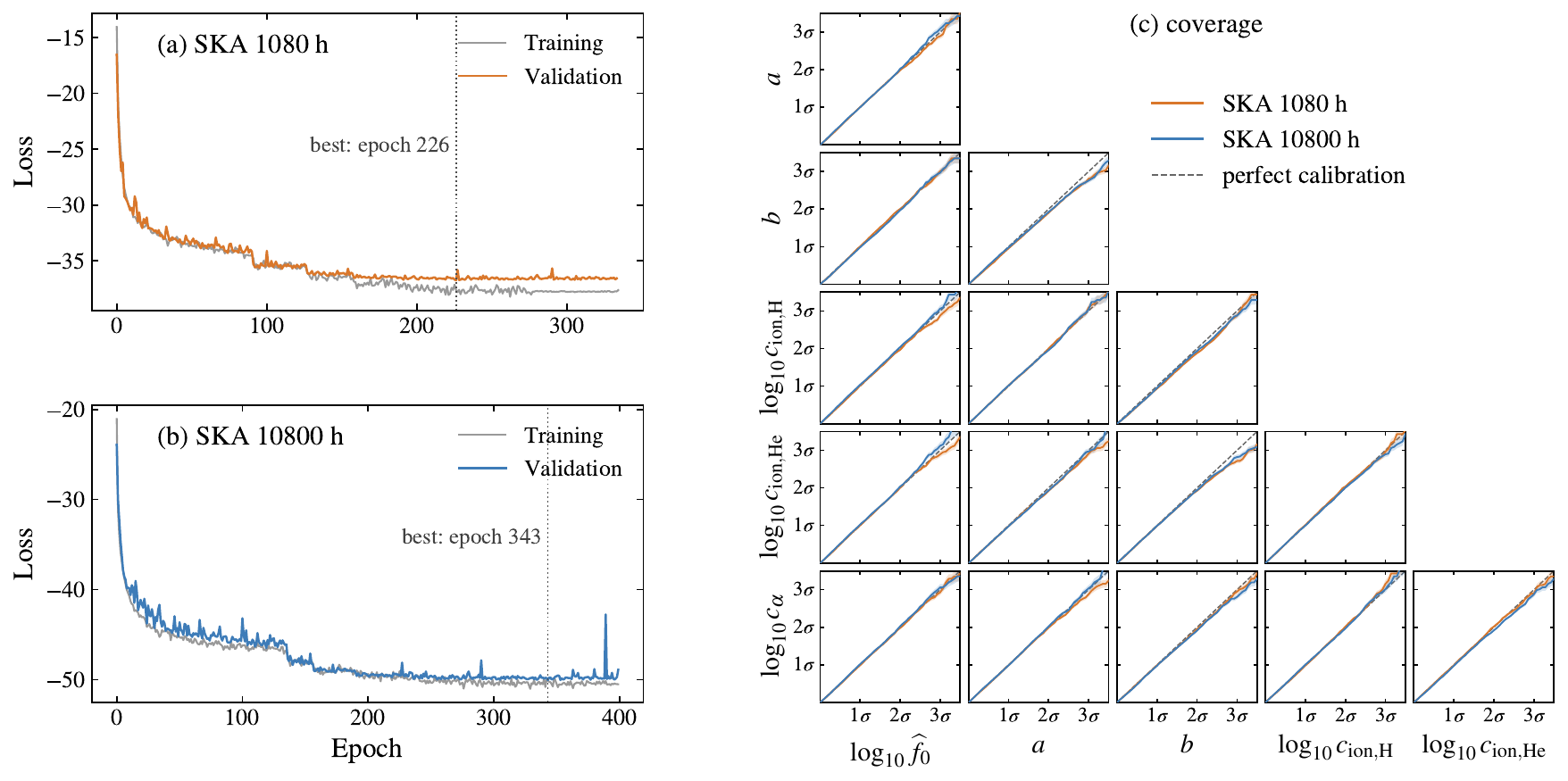}
    \caption{Training diagnostics and posterior coverage for the neural ratio estimators used in the SBI analysis. The left panels correspond to the two {\it SKA}-Low noise configurations considered in this work. Grey curves show the training loss and orange (blue) curves show the validation loss. The vertical dotted lines mark the epoch with the lowest validation loss, whose network state is used for the inference. In both cases, the losses decrease rapidly at early epochs and subsequently approach stable plateaus, with the validation loss broadly tracking the training loss and showing no sustained late-time divergence. Occasional spikes in the validation loss do not affect the overall convergence behaviour. The right panel shows the coverage test of the pairwise marginal posteriors of the EF parameters,
    $\log_{10}\widehat{f}_0$, $a$, $b$, $\log_{10}c_{\rm ion,H}$, $\log_{10}c_{\rm ion,He}$ and $\log_{10}c_{\alpha}$,
    for the networks trained with SKA noise for 1080~h (orange) and 10800~h (blue).
    Each panel shows the empirical coverage, i.e. the fraction of test simulations whose true parameters lie inside the credible region of a given level, against the expected coverage, both expressed as
    $z$-scores ($1\sigma$, $2\sigma$ and $3\sigma$ correspond to the 68.3\%, 95.4\% and 99.7\% credible levels). The shaded bands show the uncertainty of the empirical coverage, and the dashed line marks perfect calibration. Curves on the diagonal indicate calibrated posteriors, while curves below (above) it indicate overconfident (conservative) posteriors. The coverage is estimated from 5000 simulations.}
    \label{fig:sbi_training}
\end{figure*}
The dashed red lines of Fig.~\ref{fig:elec_anni} were  obtained  using  the EF parametrization introduced in equation~\ref{eq:3.1} with the EF parameters  fitted to the s-wave DM annihilation into $e^-e^+$ case. Note that in the latter case, the normalization $\widehat{f}_{0}$ is proportional to the annihilation cross-section,  $\widehat{f}_{0}=f_0\langle\sigma v\rangle/m_\chi$. We can compare the red dashed curves to the original heating deposition efficiencies $f_{\rm heat}(z)$ computed with \textit{DarkHistory} (blue lines).  In the absence of structure formation (top row), the EF would reproduce the \textit{DarkHistory} results  within a few per cent. In contrast, once the late time boost is more realistically taken into account, the EF parametrization introduced here overestimate the energy deposition at early times  ($z\gtrsim20$). Our EF is thus unable to properly  capture dark matter annihilation when accounting for the boost at late times, the strongest deviations being observed in the case of stronger boost (erfc and Einasto prescriptions). A proper EF treatment of boosted DM annihilation would thus need an extension of the parametrization introduced in equation~\ref{eq:3.1}.  
As a result, we do not propagate those fits  to the 21-cm observables.

Beyond the problem of properly accounting for the late time DM boost, extracting prospects for 21cm sensitivity to DM annihilation should account for inhomogeneous energy injection. As shown in~\cite{Sun2023}, this can already have a non-negligible impact on the 21cm signal when considering DM decays. In the case of DM annihilation the changes are expected to be even more important as the energy injection scales with the square of the DM energy density.
The illustrative case of DM annihilation shown with red lines in Fig.~\ref{fig:elec_anni}, making use of {\it DarkHistory}, only captures the mean enhancement of energy injection through $\mathcal{B}(z)$. Assessing the impact of DM annihilation on the 21-cm power spectrum requires thus an improved treatment of the spatial distribution and propagation of the injected energy \citep[see][]{sun2025} with respect to the one used here. We leave these developments, together with extensions to velocity-dependent annihilation such as $p$-wave annihilation, for future work.

\section{SBI training and convergence}\label{sec:convergence}

Figure~\ref{fig:sbi_training} shows representative training histories and coverage test for the neural ratio estimators used in our SBI analysis. We monitor the loss on both the training and validation sets as a function of epoch for the networks trained for the two {\it SKA}-Low noise configurations considered in this work.

In both cases, the training and validation losses decrease rapidly during the early stages of optimization and then approach a stable plateau. The validation loss closely follows the training loss throughout the training, with no sustained increase at late times. This behaviour indicates that the networks have converged without clear evidence for significant overfitting. The validation curves exhibit occasional short-lived excursions, particularly for the lower-noise training, but these do not alter the overall convergence trend and the loss subsequently returns to the same plateau.

The final network states are therefore taken only after the loss has stabilized. We have additionally verified that the inferred posteriors are insensitive to small changes in the selected late-training epoch. These tests support the use of the trained ratio estimators for the recovery analyses.

\section{Additional information}

This appendix summarizes the redshift binning used to construct the 21-cm power-spectrum data vector for the SBI analysis. Table~\ref{tab:zbins} lists the redshift boundaries of each lightcone chunk and the mean redshift assigned to the corresponding power spectrum.

\begin{table}
\centering
\caption{Redshift bins of the power-spectrum data vector. The lightcone is divided into chunks of $\approx256$\,cMpc, each assigned the mean redshift of its slices. In each chunk, the power spectrum is evaluated at wavenumbers  In each chunk the power spectrum is evaluated at $k = [0.17, 0.26, 0.35, 0.44, 0.54, 0.63, 0.72, 0.81, 0.90] \,\mathrm{Mpc^{-1}}$.}
\label{tab:zbins}
\begin{tabular}{c|ccc}
\hline
Bin & $z_{\rm min}$ & $z_{\rm max}$ & $z_{\rm center}$ \\
\hline
1  & 5.00  & 5.50  & 5.2  \\
2  & 5.50  & 6.07  & 5.8  \\
3  & 6.08  & 6.72  & 6.4  \\
4  & 6.73  & 7.46  & 7.1  \\
5  & 7.47  & 8.32  & 7.9  \\
6  & 8.33  & 9.31  & 8.8  \\
7  & 9.32  & 10.47 & 9.9  \\
8  & 10.48 & 11.83 & 11.1 \\
9  & 11.84 & 13.45 & 12.6 \\
10 & 13.47 & 15.40 & 14.4 \\
11 & 15.42 & 17.78 & 16.6 \\
12 & 17.80 & 20.71 & 19.2 \\
13 & 20.74 & 24.39 & 22.5 \\
14 & 24.42 & 29.09 & 26.7 \\
15 & 29.13 & 35.02 & 32.0 \\
\hline
\end{tabular}
\end{table}

\bsp	
\label{lastpage}
\end{document}